\documentclass[11pt,letterpaper]{article}
\usepackage[letterpaper,margin=1in,footskip=29pt]{geometry}
\usepackage[T1]{fontenc}
\usepackage[utf8]{inputenc}
\usepackage{amsmath,amsthm,mathtools}
\usepackage{libertine}
\usepackage[libertine]{newtxmath}
\usepackage[final]{microtype}
\usepackage{etoolbox,booktabs,enumitem,needspace,tabularx,array,placeins}
\usepackage{graphicx,caption}
\usepackage[noend]{algpseudocode}
\usepackage{xcolor,tikz}
\usetikzlibrary{arrows.meta,positioning,calc,matrix,fit,backgrounds}
\definecolor{ink}{HTML}{1C2833}
\definecolor{sea}{HTML}{104F65}
\definecolor{muted}{HTML}{414A53}
\definecolor{fog}{HTML}{F1F4F5}
\definecolor{rulegray}{HTML}{9EA9B1}
\definecolor{svBuild}{HTML}{174965}
\definecolor{svBlue}{HTML}{EAF2F8}
\definecolor{svKeep}{HTML}{05655F}
\definecolor{svMint}{HTML}{DDF2ED}
\definecolor{svLine}{HTML}{B5C6CC}
\definecolor{svText}{HTML}{425664}
\usepackage{xurl}
\DeclareUrlCommand\path{\urlstyle{same}}
\usepackage[unicode,bookmarksnumbered,bookmarksopen,bookmarksopenlevel=1,
 pdfdisplaydoctitle,colorlinks,linkcolor=sea,citecolor=sea,urlcolor=sea,
 pdftitle={A Provably Superpolynomial Quantum Speedup for Noisy Hidden Shift via Partial Trace Pauli Filtering},
 pdfauthor={Zhong-Xia Shang},
 pdfkeywords={Noisy hidden shift, Partial Trace Pauli Filtering, Fourier sampling, correlation search, quantum algorithms},
 pdfsubject={Recovering the noisy cyclic shift of a random binary string}]{hyperref}
\usepackage[nameinlink,noabbrev]{cleveref}
\usepackage{bookmark}
\newcounter{algorithm}
\newenvironment{procedureblock}[1]{%
  \par\medskip\noindent\begin{minipage}{\linewidth}%
  \refstepcounter{algorithm}\hrule height .7pt\relax\vspace{5pt}%
  \noindent\textbf{Algorithm \thealgorithm.}\enspace #1\par
  \vspace{4pt}\hrule\vspace{4pt}
}{%
  \par\vspace{4pt}\hrule height .7pt\relax
  \end{minipage}\par\medskip
}
\newtheorem{theorem}{Theorem}
\newtheorem{lemma}[theorem]{Lemma}

\newtheorem{proposition}[theorem]{Proposition}
\theoremstyle{definition}

\newtheorem{problem}{Problem}
\theoremstyle{remark}

\crefname{theorem}{Theorem}{Theorems}
\crefname{problem}{Problem}{Problems}
\crefname{proposition}{Proposition}{Propositions}
\crefname{lemma}{Lemma}{Lemmas}
\crefname{corollary}{Corollary}{Corollaries}
\crefname{section}{Section}{Sections}
\crefname{subsection}{Section}{Sections}
\crefname{algorithm}{Algorithm}{Algorithms}
\crefname{equation}{Eq.}{Eqs.}
\crefname{figure}{Fig.}{Figs.}
\crefname{table}{Table}{Tables}
\creflabelformat{equation}{#2\textup{(#1)}#3}
\newcommand{\lead}[2][.]{\par\addvspace{7pt plus 2pt minus 1pt}\Needspace{2.8\baselineskip}\noindent\textbf{#2#1}\enspace\ignorespaces}
\newcommand{\E}{\mathbb E}

\newcommand{\Z}{\mathbb Z}
\newcommand{\Prb}{\mathbb P}
\newcommand{\ind}{\mathbf 1}
\newcommand{\tr}{\operatorname{Tr}}

\newcommand{\poly}{\operatorname{poly}}
\newcommand{\tO}{\widetilde O}
\newcommand{\ket}[1]{\lvert #1\rangle}
\newcommand{\bra}[1]{\langle #1\rvert}
\newcommand{\kb}[2]{\ket{#1}\!\bra{#2}}
\newcommand{\reg}[1]{\mathsf{#1}}
\newcommand{\ii}{\mathrm{i}}
\newcommand{\laglist}{\mathcal L}
\setlist{topsep=4pt,itemsep=2.5pt,parsep=0pt,leftmargin=1.65em}
\allowdisplaybreaks[1]
\pretocmd{\section}{\Needspace{6\baselineskip}}{}{}
\pretocmd{\subsection}{\Needspace{5\baselineskip}}{}{}
\title{Provably Superpolynomial Quantum Speedup for Noisy Hidden Shift via Partial Trace Pauli Filtering}
\author{Zhong-Xia Shang}
\newcommand{\affiliation}{%
  Department of Mathematical Sciences, University of Copenhagen,
  Universitetsparken 5, 2100 Copenhagen, Denmark.\\
  Email: \mbox{\href{mailto:zhongxia.shang@math.ku.dk}{\nolinkurl{zhongxia.shang@math.ku.dk}}}}
\newcommand{\titlefootnote}[1]{%
  \begingroup\renewcommand{\thefootnote}{\fnsymbol{footnote}}%
  \footnote{#1}\endgroup\setcounter{footnote}{0}}
\date{}
\makeatletter
\renewcommand{\maketitle}{%
  \thispagestyle{empty}\pdfbookmark[1]{Title and abstract}{paper.front}
  \vspace*{30pt}%
  \begingroup\centering
  {\fontsize{19}{23.6}\selectfont\bfseries\@title\par}%
  \vspace{22pt}%
  {\fontsize{14}{18}\selectfont\@author
   \ifdefempty{\affiliation}{}{\titlefootnote{\affiliation}}\par}%
  \endgroup
  \vspace{32pt}}
\makeatother
\renewenvironment{abstract}{%
 \par\begingroup\centering{\large\bfseries Abstract\par}\endgroup
 \vspace{9pt}\list{}{\setlength{\leftmargin}{2.6em}\setlength{\rightmargin}{2.6em}%
 \setlength{\topsep}{0pt}\setlength{\partopsep}{0pt}%
 \setlength{\parsep}{8pt}\setlength{\listparindent}{0pt}}\item\relax\ignorespaces
}{\endlist\par}
\apptocmd{\thebibliography}{\setlength{\itemsep}{1pt}\setlength{\parsep}{0pt}}{}{}
\newcommand{\localdisplaygaps}{%
  \setlength{\abovedisplayskip}{7pt plus 2pt minus 2pt}%
  \setlength{\belowdisplayskip}{7pt plus 2pt minus 2pt}%
  \setlength{\abovedisplayshortskip}{1pt plus 1pt}%
  \setlength{\belowdisplayshortskip}{4pt plus 1pt minus 1pt}}
\apptocmd{\normalsize}{\localdisplaygaps}{}{}
\begin{document}
\localdisplaygaps
\pagenumbering{roman}
\maketitle
\begin{abstract}
We solve the noisy hidden shift problem at a constant noise rate with a superpolynomial quantum speedup. This resolves an open problem of [Montanaro, Algorithmica 2017]. In this problem, $g$ is a cyclic shift of a uniformly random binary string $f$ of length $2^n$, with each bit flipped independently with probability $p \le \theta$ for a constant noise threshold $\theta < 1/2$. Classical algorithms need $\Omega(2^{n/2})$ queries and time, and at constant noise the best previous quantum algorithms use $\tilde{O}(2^{n/2})$. Our algorithm recovers the shift with probability $1-o(1)$ using $2^{O(\sqrt{n})}$ quantum queries and $2^{O(n/\log n)}$ total time, a speedup larger than any polynomial.
  The algorithm is based on a new quantum algorithmic primitive, partial trace Pauli filtering (PTPF), built on the non-diagonal density matrix encoding (NDME) technique in [Shang et al., Phys. Rev. Lett. 2025]. PTPF encodes information with the Pauli operators $I$ and $X$ in an
off-diagonal block of a density matrix and filters it by a partial
trace, which keeps $I$ and removes $X$ without postselection. The rest is classically decoding the solution from the measurement samples, using a method that we call the pairing sieve. With $n^{1+o(1)}$ queries the time is $2^{O(n/\log\log n)}$, and with $O(n)$ queries it is $\tilde{O}(2^n)$.
  The algorithm extends to functions $f,g$ with real values in $[-1,1]$. Using $2^{O(\sqrt{n})}$ queries and $2^{O(n/\log n)}$ time, it lists all shifts of absolute correlation at least $a$ and none below $a/2$, for $a \ge 1/\mathrm{poly}(n)$ under a polynomial bound on the sum of fourth powers of the correlations.
\end{abstract}

\clearpage
\thispagestyle{empty}\pdfbookmark[1]{Contents}{paper.toc}
\begingroup\hypersetup{linkcolor=black}
\tableofcontents
\endgroup

\clearpage
\pagenumbering{arabic}

\section{Introduction}\label{sec:intro}

A central question in quantum computing is which problems admit a
quantum speedup, and how large it can be. Superpolynomial speedups are
known for few problems with certain promises. The best known
promise is exact periodicity: Shor's algorithms for factoring and
discrete logarithms~\cite{shor} find the period of an exactly periodic
function. Without a promise, Grover's algorithm~\cite{grover} gives a
quadratic speedup for search, and no quantum algorithm does
better~\cite{bbbv}. In practice, a quadratic speedup may be lost to the
overhead of error correction~\cite{babbush}.

Many search problems lie between these two cases. Their inputs have
structure, but noise makes it inexact: a signal arrives with errors, or
a pattern matches only approximately. Such noise breaks an exact period
or an exact shift. At a constant noise rate, the algorithms that rely on
exactness no longer apply, and it is unclear whether a superpolynomial
speedup survives. We study this question for one such problem.

Suppose we rotate a random string of $2^n$ bits by $s$ positions and
flip each bit independently with probability $p<1/2$. How many bits
must we read to find $s$? Given a proposed shift $t$, we can compare a random bit of the copy
with the bit $t$ positions ahead in the original. At $t=s$ the bits
agree with probability $1-p$. At any other fixed shift the two
source bits are independent and agree with probability $1/2$.
For $p$ bounded away from $1/2$, a few comparisons suffice to
\emph{test} a shift. The difficulty is to \emph{find} it among
$2^n$ possibilities.

This is the noisy hidden shift problem studied by Andoni, Hassanieh,
Indyk and Katabi~\cite{andoni}. Montanaro~\cite[Sec.~6]{montanaro}
asked whether a quantum algorithm could outperform classical algorithms
at a constant noise rate. His algorithm finds exact matches in random
data and tolerates noise that decreases sufficiently fast with the
string length. Because it relies on exact matches, this approach does not carry over to a constant noise rate. Any randomized classical algorithm needs
$\Omega(2^{n/2})$ queries, and hence as much
time~\cite{batu,andoninguyen,andoni}. The best previous quantum
algorithms use $\tO(2^{n/2})$ queries and time at constant
noise~\cite{bhmt,knw,habib}, which does not beat this bound. Can a
quantum algorithm achieve a superpolynomial speedup? In this work, we show the answer is positive.

\subsection{Results}\label{sec:results}

\begin{problem}[Noisy hidden shift]\label{prob:shift}
Index binary strings of length $2^n$ by $\Z_{2^n}$, so that indices are
cyclic. Fix an unknown shift $s\in\Z_{2^n}$ and an
unknown noise rate $p\le\theta$, where the \emph{noise threshold}
$0\le\theta<1/2$ is a known constant. Draw a uniformly random string
$f$. Independently for each $y$,
set $g(y)$ to $f(y+s)$ with probability $1-p$ and to its complement
otherwise. Both strings are drawn once and then stay fixed. Given query
access to $f$ and $g$, find $s$.
\end{problem}

We give a quantum algorithm for every constant noise rate below $1/2$.
A classical query returns one bit of $f$ or $g$. A quantum query selects
the string and the position coherently ($\ket{x,r}$ to $\ket{x,r\oplus f_b(x)}$, where
$f_0=f$ and $f_1=g$). If a classical circuit of size $S$ computes $f_b(x)$,
Bennett's reversible simulation~\cite{bennett} allows us
to implement the corresponding quantum query with $O(S)$
gates, using additional workspace.
We work in the oracle model and assume that each query,
classical or quantum, takes $O(1)$ time.
We count queries $Q$ and total time $T$, including
classical decoding (post-processing).

\begin{theorem}[Noisy hidden shift]\label{th:shift}
For every noise threshold $0\le\theta<1/2$, a uniform quantum algorithm
solves \cref{prob:shift} for any shift $s$ and any $p\le\theta$ with
probability $1-o(1)$ over $f$, the noise and the algorithm, using
\begin{equation}\label{eq:rates}
 Q=2^{O(\sqrt n)}\qquad\text{and}\qquad T=2^{O(n/\log n)}.
\end{equation}
With fewer queries, one can take $Q=n^{1+o(1)}$ and $T=2^{O(n/\log\log n)}$,
or $Q=O(n)$ and $T=\tO(2^n)$. In contrast, any randomized classical algorithm that solves
\cref{prob:shift} with constant probability needs $\Omega(2^{n/2})$
queries~\cite{batu,andoninguyen,andoni}, and hence $\Omega(2^{n/2})$
time.
\end{theorem}

The classical bound is known~\cite{andoni} and holds even for a uniformly random
shift $s$. We include the short argument, which counts collisions as
in~\cite{batu}. A read of $f$ at position $x$ and a read of $g$ at
position $y$ involve the same bit of $f$ only if $x-y=s$. Call such a
pair of queries a \emph{collision}. Until a collision occurs, the
algorithm has read distinct bits of $f$, some of them flipped by the
noise. Its answers are then independent uniform bits, whatever $s$ is,
so the run proceeds as if every answer were a fresh uniform bit. Such
an idealized run does not depend on $s$. With $q$ queries it contains at
most $q^2/4$ pairs $(x,y)$, and each satisfies $x-y=s$ with probability
$2^{-n}$. Hence a collision occurs with probability at most
$(q^2/4)/2^n$. If no collision occurs, the output is that of the
idealized run, which equals $s$ with probability $2^{-n}$. An algorithm
with $q$ queries therefore finds $s$ with probability at most
$(q^2/4+1)/2^n$, and a constant success probability requires
$q=\Omega(2^{n/2})$. The argument does not use the noise rate and covers
adaptive randomized algorithms.

\lead{From noisy shifts to correlation search}
Write the bits of the two strings as signs, with $0$ represented by
$+1$ and $1$ by $-1$. At shift $t$ the fraction of agreements is then
$(1+C_{fg}(t))/2$, where
\[
 C_{fg}(t)=\frac1{2^n}\sum_{y\in\Z_{2^n}} f(y+t)g(y)
\]
is the correlation at shift $t$. With high probability the noisy strings
have only one large correlation, at $s$.

The same formula defines $C_{fg}(t)$ for functions with values in
$[-1,1]$. Two fixed functions may
have several large correlations. The next theorem finds all shifts at
which $|C_{fg}(t)|$ is large. A quantum query now returns one entry of
$f$ or $g$, a real number in $[-1,1]$, instead of one bit.

\Needspace{16\baselineskip}
\begin{theorem}[Correlation search over shifts]\label{th:fg}
Let $f,g\colon\Z_{2^n}\to[-1,1]$ be fixed functions with coherent
entry access. Fix $d,A,c>0$ and a known threshold $0<a\le1$.
Assume that for some unknown shift $t^*$ the following bounds hold
\begin{align}
  &\text{Signal at the desired shift} && |C_{fg}(t^*)|\ge a\ge n^{-d},
     \label{eq:fgsignal}\\
  &\text{Fourth moment over all shifts} && \sum_{t\in\Z_{2^n}}|C_{fg}(t)|^4\le n^A .
     \label{eq:fgmoment}
\end{align}
Then, for all sufficiently large $n$, each of the following two algorithms
returns, with probability at least $1-2^{-cn}$, a list $\laglist$ satisfying
\begin{equation}\label{eq:fglist}
 \{t:|C_{fg}(t)|\ge a\}\ \subseteq\ \laglist\
 \subseteq\ \{t:|C_{fg}(t)|\ge a/2\}.
\end{equation}
The \emph{scan} uses $O_c(n/a^2)$ quantum queries and $\tO(2^n/a^2)$ total time.
The \emph{pairing sieve} uses $2^{O(\sqrt n)}$ quantum queries and
$2^{O(n/\log n)}$ total time. 
\end{theorem}

The list contains $t^*$. Each entry contributes at least $(a/2)^4$
to the sum in \eqref{eq:fgmoment}, so the list has at most
$16n^A/a^4$, a polynomial number of entries. If every other correlation has magnitude below
$a/2$, the list consists of $t^*$ alone. 

\subsection{Applications and related works}\label{sec:intro-context}

\lead{Applications of hidden shift}
The noisy hidden shift problem and its generalizations can be viewed as the underlying problem for various real-world applications. A GPS receiver must find where a noisy recording $g$ begins in a
satellite's repeating code $f$. This position is the shift $s$ of
\cref{prob:shift}. Shifts locate
packets in ultrawideband signals and patterns in text. They give motion
vectors in video and acoustic delays used to track animals or locate
events~\mbox{\cite{andoni}}. Related correlation problems also arise in signal
processing and imaging. For white observations, the
largest cross-correlations identify which taps to
retain in a sparse finite impulse response filter~\mbox{\cite{wso}}.
The signs of a Gaussian time series can be used to
estimate its lagged correlations~\mbox{\cite{cam}}.
In a Poisson model of overlapping copies of a template,
the image autocorrelation depends on how much the
template overlaps with its translates~\mbox{\cite{lastpenrose}}.

\lead{Partial Trace Pauli Filtering (PTPF)}
The primitive builds on the Pauli encoding in Ref.~\cite{shang} and on the non-diagonal density matrix encoding (NDME) in Ref.~\cite{sgaz}. 

\lead{Previous work on noisy hidden shift}
\Cref{tab:prior} compares the known bounds for the (noisy) hidden shift problem, including both quantum and classical ones. For noise rates
$p\le2^{-c\sqrt n}$ with a constant $c$, Montanaro~\cite{montanaro} gives a
quantum algorithm with $2^{O(\sqrt n)}$ queries and time. At
constant noise, Andoni et al.~\cite{andoni} reduce the classical
problem to finding a closest pair. The $\tO(2^{n/2})$ quantum time
bound in \cref{tab:prior} follows from approximate pattern
matching~\cite{habib}, with $g$ as the pattern and two copies of $f$
as the text. Without noise, cyclic shifts of injective functions give the dihedral
hidden subgroup problem, which Kuperberg's sieve~\cite{kuperberg} solves
in time $2^{O(\sqrt n)}$. There are also other settings. Polynomial time
suffices for a shifted Legendre symbol~\cite{vdhi} and, for any constant
$\varepsilon>0$, for $2^{\varepsilon n}$ successively shifted copies~\cite{cvd}. For shifts by
bitwise XOR, bent functions need $O(1)$ queries~\cite{roetteler}, and
random Boolean functions take polynomial time~\cite{grr}, or two queries
for known $f$~\cite{ckor}. All of these results assume exact shifts.

\begin{table}[!ht]
\caption{Results comparison of the noisy hidden shift on a random string of length $2^n$ with
noise rate $p$. }
\label{tab:prior}
\centering\renewcommand{\arraystretch}{1.15}
\setlength{\tabcolsep}{3.4pt}
\begin{tabular*}{\linewidth}{@{\extracolsep{\fill}}lccccl@{}}
\toprule
Noise rate $p$ & \multicolumn{2}{c}{Classical} & \multicolumn{2}{c}{Quantum} & \\
\cmidrule(lr){2-3}\cmidrule(lr){4-5}
 & queries & time & queries & time & Ref.\\
\midrule
$p=0$ & $\widetilde\Theta(2^{n/2})$ & $\tO(2^{n/2})$ & $2^{O(\sqrt n)}$ & $2^{O(\sqrt n)}$ & \cite{kuperberg,montanaro}\\
$0<p\le2^{-c\sqrt n}$ & $\widetilde\Theta(2^{n/2})$ & $\tO(2^{n/2})$ & $2^{O(\sqrt n)}$ & $2^{O(\sqrt n)}$ & \cite{montanaro}\\
constant $p\le\theta<1/2$ & $\widetilde\Theta(2^{n/2})$ & $O(2^{0.641n})$~\cite{andoni} & $\tO(2^{n/2})$ & $\tO(2^{n/2})$ & \cite{bhmt,habib}\\
\midrule
constant $p\le\theta<1/2$ & $\Omega(2^{n/2})$ & & $O(n)$ & $\tO(2^n)$ & \cref{th:shift}\\
 & & & $n^{1+o(1)}$ & $2^{O(n/\log\log n)}$ & \cref{th:shift}\\
 & & & $2^{O(\sqrt n)}$ & $2^{O(n/\log n)}$ & \cref{th:shift}\\
\bottomrule
\end{tabular*}
\end{table}

\lead{Pairing sieve}Two earlier algorithms inspired our pairing sieve rule. Blum, Kalai and
Wasserman (BKW)~\cite{bkw} group binary examples that agree on
a block of bits and add them modulo two to cancel that block. They
learn parities with noise in time $2^{O(n/\log n)}$, the form of our
time bound.
Kuperberg~\cite{kuperberg} pairs qubits whose frequency
labels agree in their low bits, so these bits vanish when the labels
are subtracted. Montanaro~\cite{montanaro} uses this quantum
sieve for pattern matching. The BKW sieve starts from noisy examples that are given as input. A
classical algorithm for hidden shift cannot gain from it, because it
needs $\Omega(2^{n/2})$ queries in any case. In our algorithm, each
quantum query returns a sample that plays the role of such an
example, with a phase in place of the parity. We show that a classical sieve can recover the shift from a single table of these samples, even though the frequencies are nonuniform and small correlations at other shifts can accumulate during pairing.

\FloatBarrier

\subsection{Explaining the idea}\label{sec:intro-record}

Return to the noisy strings of \cref{prob:shift}. At the true shift
$s$, the products $f(y+s)g(y)$ are the noise signs and have mean $1-2p$.
At every other shift the mean is zero. With high probability over the
two strings, $C_{fg}(s)$ is at least a positive constant and every
other correlation is small.

\begin{figure}[!t]
\centering
\begin{tikzpicture}[x=1pt,y=-1pt,inner sep=0pt,outer sep=0pt,
  every node/.style={text=ink,font=\normalsize},
  wire/.style={line width=.6pt,svText},
  gate/.style={draw=svBuild,line width=.75pt,fill=white,rounded corners=1.5pt},
  keepgate/.style={draw=svKeep,line width=.75pt,fill=svMint,rounded corners=1.5pt},
  side/.style={font=\small,text=svText},
  head/.style={font=\bfseries\small},
  note/.style={font=\small},
  outarrow/.style={-{Stealth[length=4pt,width=3.6pt]},line width=.6pt,svText},
  mainarrow/.style={-{Stealth[length=5pt,width=4.5pt]},line width=1pt,svBuild}]
\draw[svLine,line width=.6pt,fill=fog,rounded corners=3pt] (4,-2) rectangle (242,72);
\draw[svLine,line width=.6pt,fill=fog,rounded corners=3pt] (0,2) rectangle (238,76);
\draw[svBuild,line width=.7pt,fill=white,rounded corners=3pt] (-4,6) rectangle (234,80);
\node[side,anchor=west] at (2,23) {control};
\node[side,anchor=west] at (2,45) {address};
\node[side,anchor=west] at (2,67) {label};
\node[anchor=east] at (57,23) {$\ket+$};
\node[anchor=east] at (57,45) {$\ket u$};
\node[anchor=east] at (57,67) {$I/2$};
\draw[wire] (61,23)--(175,23) (61,45)--(139,45) (61,67)--(141,67);
\draw[wire,line width=.8pt] (141,61)--(141,73) (144,63)--(144,71) (147,65)--(147,69);
\draw[svBuild,line width=.75pt] (82,25.5)--(82,36) (114,23)--(114,36);
\draw[gate] (71,36) rectangle (93,76);
\draw[gate] (103,36) rectangle (125,76);
\node at (82,56) {$U$};
\node at (114,56) {$V$};
\draw[svBuild,line width=.75pt,fill=white] (82,23) circle[radius=2.5];
\fill[svBuild] (114,23) circle[radius=2.5];
\draw[gate] (175,13) rectangle (205,33);
\node[font=\small] at (190,23) {$X/Y$};
\draw[outarrow] (205,23)--(217,23);
\node[anchor=west] at (219,23) {$w$};
\draw[wire] (161,45)--(175,45);
\draw[keepgate] (139,35) rectangle (161,55);
\node[text=svKeep] at (150,45) {$\mathcal F$};
\draw[keepgate] (175,35) rectangle (205,55);
\draw[svKeep,line width=.7pt] (182,50) .. controls (182,39) and (198,39) .. (198,50);
\draw[svKeep,line width=.7pt,-{Stealth[length=3pt,width=2.6pt]}] (190,50)--(196,39);
\draw[outarrow] (205,45)--(217,45);
\node[anchor=west,text=svKeep] at (219,45) {$K$};
\draw[mainarrow] (246,39)--(261,39);
\draw[svBuild,line width=.7pt,fill=svBlue,rounded corners=3pt] (265,2) rectangle (329,76);
\node at (297,15) {$(K_1,\Lambda_1)$};
\node at (297,31) {$(K_2,\Lambda_2)$};
\node at (297,46) {$\vdots$};
\node at (297,63) {$(K_m,\Lambda_m)$};
\draw[mainarrow] (333,39)--(348,39);
\draw[svKeep,line width=.7pt,fill=svMint,rounded corners=3pt] (352,17) rectangle (434,61);
\node[text=svKeep] at (393,32) {pairing sieve};
\node[note] at (393,48) {\cref{sec:sieve}};
\draw[mainarrow] (438,39)--(452,39);
\node[anchor=west] at (455,39) {$s$};
\node[head,text=svBuild] at (117,-11) {Quantum runs};
\node[head,text=svBuild] at (297,-11) {Samples};
\node[head,text=svKeep] at (393,-11) {Classical decoding};
\node[note] at (117,93) {$m=2^{O(\sqrt n)}$ runs, one query each};
\node[note] at (297,93) {$\E[\Lambda\omega_{2^n}^{-Kt}]=\frac14C_{fg}(t)$};
\node[note] at (393,93) {time $2^{O(n/\log n)}$};
\end{tikzpicture}
\caption{The algorithm. Each run makes a single query, in which $U$ adds
$f(x)$ to the label on branch $\ket0$ and $V$ adds $g(y)$ on branch
$\ket1$, and returns one sample $(K,\Lambda)$. The weight $\Lambda$ is
computed from $w$, the basis and a random sign. The costs shown are
those of the pairing sieve in \cref{th:shift}.}
\label{fig:circuit}
\end{figure}
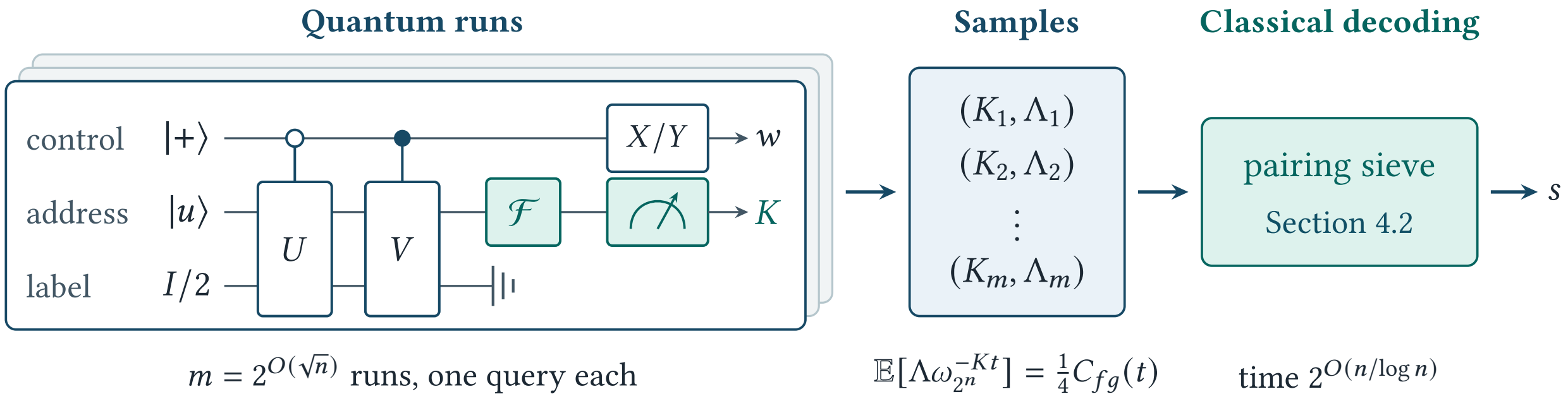

The algorithm has three parts (\cref{fig:circuit}). We encode the
comparisons between all
pairs of positions in an \mbox{off-diagonal} block of a density matrix. A
partial trace keeps only the matches, and a measurement turns them into
classical samples. The rest is classical decoding, which the pairing
sieve speeds up.

\lead{Encoding in an off-diagonal block}
Consider the matrix with a $1$ at $(x,y)$ if $f(x)=g(y)$ and a $0$
otherwise. A shift $t$ selects the cyclic diagonal $x-y=t$, and the sum
along that diagonal counts the matches at $t$. This match matrix thus
contains the correlations at all shifts.

Prepare the address register in the uniform superposition
$\ket u=2^{-n/2}\sum_x\ket x$. Its density matrix
$\kb uu=2^{-n}\sum_{x,y}\kb xy$ contains both addresses.
Put a control qubit in $\ket+$ and consider the upper right block of
the state, in row $0$ and column $1$ of the control. An operation on
branch $0$ acts on the left side of this block and an operation on
branch $1$ acts on the right side, so we can handle $x$ and $y$
separately. Put a label qubit in the maximally mixed state $I/2$. On
branch $0$ flip it if the
bit of $f$ is $1$, and on branch $1$ do the same with $g$. Each term
$\kb xy$ of the block now carries the label $I/2$ if $f(x)=g(y)$ and
$X/2$ otherwise. The block thus records all $2^{2n}$ comparisons.

\lead{Filtering by a partial trace}
Since $\tr(I/2)=1$ and $\tr(X/2)=0$,
discarding the label qubit keeps every match and removes every
mismatch, without postselection. The remaining block is the scaled match
matrix. \Cref{sec:encoding} does this for
arbitrary matrices and labels (\cref{fig:ptpf}).

To read the block, measure the address in the Fourier basis and the
control in a randomly chosen $X$ or $Y$ basis. The address gives a
frequency $K$ and the control gives a weight. To remove the baseline
agreement of $1/2$, we compare $f$ with $\sigma g$ for a fresh fair
sign $\sigma$ and multiply the weight by $\sigma$. The resulting sample
$(K,\Lambda)$ satisfies
\[
 \E[\Lambda\omega_{2^n}^{-Kt}]=\tfrac14 C_{fg}(t),
 \qquad \omega_{2^n}=\exp(2\pi\ii/2^n).
\]
Indeed, at frequency $k$ a matrix entry $(x,y)$ carries the phase
$\omega_{2^n}^{k(x-y)}$. Multiplication by $\omega_{2^n}^{-kt}$ and summation
over $k$ select precisely the entries with $x-y=t$. Only the final
phase factor depends on $t$, so we can choose the shift after the
measurement.

\lead{Classical decoding}
All queries are now done, and the rest is classical. We have to find
the peak of the correlation from the measured samples. Averaging the
weighted phases of $O(n)$ samples gives constant accuracy at all $2^n$
shifts with high probability. A scan over all shifts then finds $s$,
but it takes $\tO(2^n)$ time.

The pairing sieve reduces the time to $2^{O(n/\log n)}$, at the cost
of $2^{O(\sqrt n)}$ queries. Suppose $2^n=bM$ and we want just
$s\bmod M$. Group the samples into buckets by their frequency modulo
$b$, take two samples from the same bucket and multiply one phase by
the conjugate of the other. The two frequencies differ by a multiple of
$b$, so the new phase depends only on $t\bmod M$. We can now give a
single score to each class of shifts that agree modulo $M$. Repeating
this gives a list of samples at each modulus of a decreasing chain
(\cref{fig:chain}). The last list gives the low bits of $s$, and
each earlier list adds one more block.

The peak must remain visible along the chain. Many small correlations
can contribute to one class. Before pairing, we therefore multiply the
phases of $r$ samples drawn with replacement from the table of measured
samples. Given the table, this raises each table score to its
$r$th power and suppresses small scores relative to the peak. If two
independent samples from a bucket have mean phase $z$, their pair has
mean $|z|^2$. Averaging these squared magnitudes with the bucket
probabilities gives at least the squared magnitude of the original
mean, so each round of pairing squares a lower bound on the signal.
Reading several bits per block limits the number of rounds. Pairing
also makes the samples dependent. In \cref{sec:cost} we show that their
averages still give accurate scores, by comparing each round with an
experiment that uses fair coins.

\lead{Organization}
\Cref{sec:encoding} introduces Partial Trace Pauli Filtering.
\Cref{sec:tables} derives the measurement on $f,g$.
\Cref{sec:decoder} shows how to locate one isolated correlation peak
from the measured samples. \Cref{sec:pattern} proves that the noisy
strings have such a peak with high probability and completes the proof
of \cref{th:shift}. \Cref{sec:fgproof} extends the
measurement and the decoder to bounded functions and proves \cref{th:fg}.

\FloatBarrier

\section{Partial Trace Pauli Filtering}\label{sec:encoding}

Let $\mathbf M_j$ be arbitrary complex matrices of
the same size, padded with zeros to make them square if needed, and
give each term an $h$-bit label $\lambda_j$. We want the sum of the
matrices with $\lambda_j=0$, where $0$ denotes the all-zero word. PTPF
stores the terms in an off-diagonal block of a density matrix, writes
each label as a Pauli word on an extra register and discards it.

\subsection{Storing a matrix in a density matrix}

Write the state as a $2\times2$ array of blocks in the basis of a
control qubit $\reg C$. Each block acts on two registers, the address
$\reg A$ and the label $\reg R$, in that order. In non-diagonal density
matrix encoding (NDME)~\cite{shang,sgaz}, we store a
matrix in the
upper right block $\rho_{01}$, in row $0$ and column $1$ of the control.

An off-diagonal block is useful because its two sides can be acted on
separately. Apply $U$ on branch $\ket0_{\reg C}$ and $V$ on
branch $\ket1_{\reg C}$. We obtain
\begin{equation}\label{eq:arms}
 \renewcommand{\arraystretch}{1.35}
 \rho^{\rm in}_{\reg{CAR}}=
 \begin{pmatrix}
 \rho^{\rm in}_{00}&\textcolor{sea}{\rho^{\rm in}_{01}}\\
 \rho^{\rm in}_{10}&\rho^{\rm in}_{11}
 \end{pmatrix}_{\reg C}
 \quad\xrightarrow{\ \operatorname{diag}(U,V)\ }\quad
 \widetilde\rho_{\reg{CAR}}=
 \begin{pmatrix}
 U\rho^{\rm in}_{00} U^\dagger&\textcolor{sea}{U\rho^{\rm in}_{01} V^\dagger}\\
 V\rho^{\rm in}_{10} U^\dagger& V\rho^{\rm in}_{11} V^\dagger
 \end{pmatrix}_{\reg C}.
\end{equation}
We can thus choose the operations on the two sides of the upper
right block independently. 

\subsection{Selecting the terms with label zero}

Discarding $\reg R$ should keep just the terms with label zero. A
computational basis projector $\kb{\lambda}{\lambda}$ cannot serve as
the label, since it has trace one for every $\lambda$ and every term
would survive. For a single bit we can use $I/2$ and $X/2$.
Their traces are one and zero, respectively.

For $h$-bit words $\lambda,\mu$, the corresponding Pauli words satisfy
\begin{equation}\label{eq:pauliword}
 P_\lambda=\bigotimes_{k=1}^h X^{\lambda_k},\qquad
 P_\lambda\ket r=\ket{r\oplus\lambda},\qquad
 P_\lambda P_\mu^\dagger=P_{\lambda\oplus\mu}.
\end{equation}
The last identity lets us compare two words by writing one on each
side of the block. The resulting label is zero exactly when they agree.

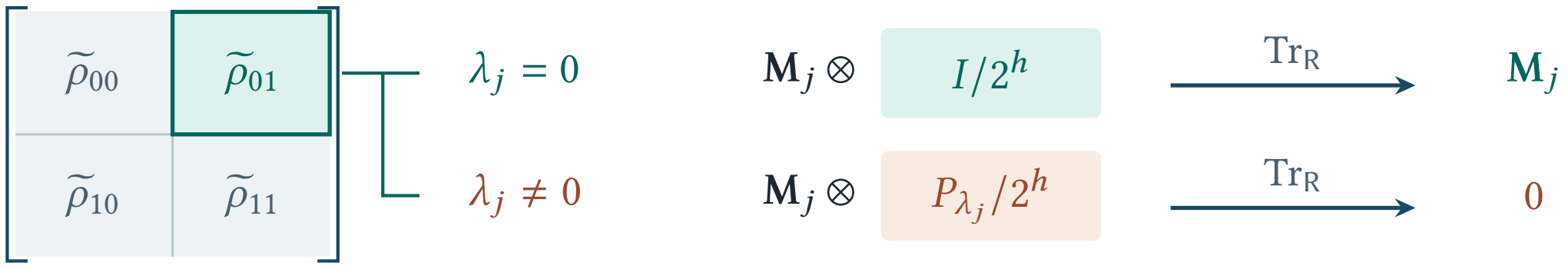
\begin{figure}[!htb]
\centering
\begingroup
\definecolor{ptWarm}{HTML}{98492E}
\definecolor{ptPeach}{HTML}{FAEBE2}
\definecolor{ptQuiet}{HTML}{EEF2F4}
\definecolor{ptMuted}{HTML}{4A606E}
\begin{tikzpicture}[x=1pt,y=-1pt,inner sep=0pt,outer sep=0pt,
  every node/.style={text=ink,font=\normalsize},
  side/.style={font=\small,text=ptMuted},
  mainarrow/.style={-{Stealth[length=5pt,width=4.5pt]},line width=1pt,svBuild}]
\fill[ptQuiet] (6,28) rectangle (83,88);
\fill[svMint] (44.5,28) rectangle (83,58);
\draw[svLine,line width=.55pt] (44.5,28)--(44.5,88) (6,58)--(83,58);
\draw[svBuild,line width=.8pt] (9,27)--(4,27)--(4,89)--(9,89)
 (80,27)--(85,27)--(85,89)--(80,89);
\draw[svKeep,line width=1pt] (44.5,28) rectangle (83,58);
\foreach \x/\y/\n/\cl in {25/43/00/ptMuted,64/43/01/svKeep,25/73/10/ptMuted,64/73/11/ptMuted}{
 \node[text=\cl] at (\x,\y) {$\widetilde\rho_{\n}$};}
\draw[svKeep,line width=.8pt] (86,43)--(96,43)--(96,73)--(105,73) (96,43)--(105,43);
\foreach \y/\relation/\pauli/\cl/\bg/\res in {
 43/{=}/{I}/svKeep/svMint/{\mathbf M_j},
 73/{\ne}/{P_{\lambda_j}}/ptWarm/ptPeach/{0}}{
 \node[text=\cl,anchor=west] at (117,\y) {$\lambda_j\relation 0$};
 \node[anchor=east] at (212,\y) {$\mathbf M_j\,{\otimes}$};
 \fill[\bg,rounded corners=2pt] (218,\y-11) rectangle (272,\y+11);
 \node[text=\cl] at (245,\y) {$\pauli/2^h$};
 \draw[mainarrow] (289,\y+3)--(349,\y+3);
 \node[side] at (319,\y-5) {$\tr_{\reg R}$};
 \node[text=\cl] at (378,\y) {$\res$};}
\end{tikzpicture}
\endgroup
\caption{The filtering step. Each term $\mathbf M_j$ of the upper right
block carries its label $\lambda_j$ as a Pauli word on $\reg R$. Tracing
out $\reg R$ keeps the terms with label zero. The common factor $\eta$
is omitted.}
\label{fig:ptpf}
\end{figure}

Suppose we have prepared a state with upper right block
\[
 \textcolor{sea}{\widetilde\rho_{01}}
 =\eta\sum_j \mathbf M_j\otimes\frac{P_{\lambda_j}}{2^h},\qquad \eta>0 .
\]
Every nonzero label puts at least one $X$ in the tensor product.
Thus $\tr(P_{\lambda_j})/2^h=\ind\{\lambda_j=0\}$, as shown in
\cref{fig:ptpf}. Discarding $\reg R$ gives
\begin{equation}\label{eq:tracefilter}
 \rho_{\reg{CA}}=\tr_{\reg R}\widetilde\rho_{\reg{CAR}}
 =\begin{pmatrix}\rho_{00}&\textcolor{sea}{\rho_{01}}\\
                   \rho_{01}^\dagger&\rho_{11}\end{pmatrix}_{\reg C},
 \qquad
 \rho_{01}=\tr_{\reg R}\widetilde\rho_{01}=\eta\sum_{j:\,\lambda_j=0}\mathbf M_j .
\end{equation}
This step requires no postselection and leaves $\eta$ unchanged.
Positivity and unit trace of the full state constrain $\eta$, and a
small surviving sum can still give a weak signal. 

For comparison, store the entries of the $\mathbf M_j$ as amplitudes of
a pure state instead,
$\ket\psi\propto\sum_j\ket{\mathbf M_j}\ket{\lambda_j}_{\reg R}$.
Discarding $\reg R$ now leaves a mixture of all labels. To keep the
terms with label zero, one has to measure $\reg R$ and postselect on
the outcome $0$, which succeeds with probability proportional to
$\|\sum_{j:\,\lambda_j=0}\ket{\mathbf M_j}\|^2$.

\section{Comparing two functions by Fourier measurement}\label{sec:tables}

Let $f,g\colon\Z_N\to\{0,1\}^h$, where $N=2^n$. At shift $t$ we
compare $f(y+t)$ with $g(y)$. Write the agreement fraction as
\[
 A_{fg}(t)=\frac{1}{N}\sum_{y\in\Z_N}\ind\{f(y+t)=g(y)\}.
\]
Given $t$, we could sample $y$ and compare two values.
We want to choose $t$ \emph{after} the measurement instead. We first put
all matching pairs in the same block of a density matrix.

\subsection{Writing the matches in the off-diagonal block}\label{sec:matching}

Give the matrix $\mathbf M_{xy}=\kb xy$ the label
$\lambda_{xy}=f(x)\oplus g(y)$. The first value is read at the row
address $x$ and the second at the column address $y$. The label is zero
exactly when the two values agree. These are the terms kept in
\cref{fig:ptpf}.
One address register suffices for both addresses.

Prepare $\ket u=N^{-1/2}\sum_x\ket x$ with $n$ Hadamard gates,
put the control in $\ket+$, and choose a computational basis state
of the label register uniformly at random. This prepares
\[
 \rho^{\rm in}_{\reg{CAR}}
 =\kb{+}{+}_{\reg C}\otimes\kb uu_{\reg A}\otimes\frac{I_{\reg R}}{2^h},
 \qquad
 \rho^{\rm in}_{01}=\frac1{2N}\sum_{x,y}\kb xy\otimes\frac{I_{\reg R}}{2^h}.
\]
Both indices come from $\kb uu$. On control branch $\ket0$ add
$f$ to $\reg R$ by XOR, and on branch $\ket1$ add $g$. In the
notation of \eqref{eq:arms} these operations are
\begin{align*}
 U&=\sum_x\kb xx\otimes\sum_r\kb{r\oplus f(x)}{r}
   =\sum_x\kb xx\otimes P_{f(x)},\\
 V&=\sum_y\kb yy\otimes\sum_r\kb{r\oplus g(y)}{r}
   =\sum_y\kb yy\otimes P_{g(y)},
\end{align*}
where the second equalities use \eqref{eq:pauliword}.
The two sides of the upper right block now carry out the comparison,
\begin{equation}\label{eq:wordpair}
 U(\kb xy\otimes I_{\reg R})V^\dagger
 =\kb xy\otimes P_{f(x)}P_{g(y)}^\dagger
 =\kb xy\otimes P_{f(x)\oplus g(y)} .
\end{equation}
Thus $\widetilde\rho_{01}=(2N)^{-1}\sum_{x,y}\kb xy\otimes
P_{f(x)\oplus g(y)}/2^h$. Applying \eqref{eq:tracefilter} gives
\[
 \rho_{\reg{CA}}=\frac1{2N}\sum_{x,y}
 \begin{pmatrix}
 \ind\{f(x)=f(y)\}&\textcolor{sea}{\ind\{f(x)=g(y)\}}\\
 \ind\{g(x)=f(y)\}&\ind\{g(x)=g(y)\}
 \end{pmatrix}_{\reg C}\otimes\kb xy_{\reg A}.
\]
In particular, the block that compares the two functions is
\begin{equation}\label{eq:equal}
 \rho_{01}=\frac1{2N}\sum_{f(x)=g(y)}\kb xy .
\end{equation}
One copy of $\rho_{\reg{CA}}$ therefore costs a single query, which reads $f$ on branch $\ket0$ and $g$ on
branch $\ket1$. 

\subsection{The Fourier measurement}\label{sec:fourier}

A match at shift $t$ occupies entry $(y+t,y)$ in \eqref{eq:equal}.
Add up the entries along this cyclic diagonal. Writing
$T_t\ket y=\ket{y+t}$, we get
\begin{equation}\label{eq:diagsum}
 S(t)=\sum_y\bra{y+t}\rho_{01}\ket y
     =\tr(T_t^\dagger\rho_{01})=\frac12 A_{fg}(t).
\end{equation}
We now describe a measurement that does not depend on $t$ and gives
$S(t)$ for every $t$ (see \cref{fig:circuit} for $h=1$).

\lead{Measurement procedure}
Write $\omega_N=\exp(2\pi\ii/N)$ and
$\mathcal F\ket j=N^{-1/2}\sum_k\omega_N^{kj}\ket k$.
Take one copy of $\rho_{\reg{CA}}$.
\begin{enumerate}[label=\arabic*.]
\item Apply $\mathcal F$ to $\reg A$ and measure $\reg A$ in the
computational basis. The outcome is the frequency $K\in\Z_N$.
\item Choose the $X$ or the $Y$ basis with equal probability and
measure the control $\reg C$ in it. The outcome is the eigenvalue
$w=\pm1$ of the corresponding Pauli matrix.
\item Store $K$ together with the weight
\begin{equation}\label{eq:lambda}
 \Lambda_{\rm raw}=
 \begin{cases}
 w & \text{in the $X$ basis},\\
 -\ii w & \text{in the $Y$ basis}.
 \end{cases}
\end{equation}
\end{enumerate}
\begin{lemma}[Fourier measurement]\label[lemma]{lem:fourier}
Let $(K,\Lambda_{\rm raw})$ be the outcome of the procedure on a state
$\rho_{\reg{CA}}$ with upper right block $\rho_{01}$. For every shift
$t$,
\begin{equation}\label{eq:fourierblock}
 \E[\Lambda_{\rm raw}\omega_N^{-Kt}]=\tr(T_t^\dagger\rho_{01}).
\end{equation}
In particular, for the block \eqref{eq:equal},
\begin{equation}\label{eq:matches}
 A_{fg}(t)=2S(t)=2\,\E[\Lambda_{\rm raw}\omega_N^{-Kt}].
\end{equation}
\end{lemma}
\begin{proof}
Outcome $K=k$ projects $\reg A$ onto the state
$\ket{\phi_k}=\mathcal F^\dagger\ket k$. Take the corresponding
matrix element of all four blocks of $\rho_{\reg{CA}}$,
\[
 \tau_k=\begin{pmatrix}a_k&\textcolor{sea}{c_k}\\
        \overline{c_k}&d_k\end{pmatrix},\qquad
 a_k=\bra{\phi_k}\rho_{00}\ket{\phi_k},\quad
 c_k=\bra{\phi_k}\rho_{01}\ket{\phi_k},\quad
 d_k=\bra{\phi_k}\rho_{11}\ket{\phi_k}.
\]
This is the state of the control after outcome $k$, weighted by the
probability of that outcome. Measuring it in the two bases gives
\begin{align*}
 \text{$X$ basis:}&\quad
   \E[w\ind\{K=k\}]=\tr(X\tau_k)=c_k+\overline{c_k}=2\Re c_k,\\
 \text{$Y$ basis:}&\quad
   \E[w\ind\{K=k\}]=\tr(Y\tau_k)=\ii(c_k-\overline{c_k})=-2\Im c_k.
\end{align*}
Each basis has probability $1/2$, so the weight \eqref{eq:lambda}
satisfies
\[
 \E[\Lambda_{\rm raw}\ind\{K=k\}]
 =\tfrac12(2\Re c_k)+\tfrac12(-\ii)(-2\Im c_k)=c_k .
\]
A shift only multiplies
$\ket{\phi_k}=N^{-1/2}\sum_j\omega_N^{-kj}\ket j$ by a phase,
$T_t\ket{\phi_k}=\omega_N^{kt}\ket{\phi_k}$, so
$T_t^\dagger=\sum_k\omega_N^{-kt}\kb{\phi_k}{\phi_k}$. Multiplying by
$\omega_N^{-kt}$ and summing over $k$ therefore gives
\[
 \E[\Lambda_{\rm raw}\omega_N^{-Kt}]
 =\sum_k\omega_N^{-kt}c_k
 =\tr(T_t^\dagger\rho_{01}),
\postdisplaypenalty=10000
\]
which is \eqref{eq:fourierblock}. For the block \eqref{eq:equal}, the
right side equals $S(t)=A_{fg}(t)/2$ by \eqref{eq:diagsum}. This gives
\eqref{eq:matches}.
\end{proof}

\lead{From agreement to signed correlation}
For binary values, write $0$ as $+1$ and $1$ as $-1$. A match gives
product $+1$ and a mismatch gives $-1$. Thus
\begin{equation}\label{eq:corr}
 C_{fg}(t)=\frac1N\sum_y f(y+t)g(y)=2A_{fg}(t)-1=4S(t)-1 .
\end{equation}
Equation~\eqref{eq:corr} already lets us estimate the correlation
at any shift. The decoder in \cref{sec:sieve}, however, multiplies
samples. For $r$ independent runs, the product of the
raw weighted phases $\Lambda_{\rm raw}\omega_N^{-Kt}$ has mean
$S(t)^r=((1+C_{fg}(t))/4)^r$. Even when $C_{fg}(t)=0$, this leaves
a contribution $4^{-r}$. A random sign removes it before the products
are taken and keeps each weight of modulus one.

Draw a fair sign $\sigma$ in each run and compare $f$ with $\sigma g$. Operationally, when $\sigma=-1$ we apply a CNOT from $\reg C$ to $\reg R$
after the query, which flips the label on branch $\ket1$. Now, only the off-diagonal blocks change,
\begin{equation}\label{eq:block}
 \rho^\sigma_{\reg{CA}}=\frac1{4N}\sum_{x,y}
 \begin{pmatrix}
 1+f(x)f(y)&\textcolor{sea}{1+\sigma f(x)g(y)}\\
 1+\sigma g(x)f(y)&1+g(x)g(y)
 \end{pmatrix}_{\reg C}\otimes\kb xy_{\reg A}.
\end{equation}
Sum along $x-y=t$ in the upper right block and multiply by the same
sign $\sigma$. On averaging over $\sigma$ the constant disappears,
\begin{equation}\label{eq:diag}
 \tr(T_t^\dagger\rho^\sigma_{01})=\frac{1+\sigma C_{fg}(t)}4,\qquad
 \E_\sigma[\sigma\tr(T_t^\dagger\rho^\sigma_{01})]=\frac{C_{fg}(t)}4.
\end{equation}
Hence for $\Lambda=\sigma\Lambda_{\rm raw}$, \cref{lem:fourier} gives
\begin{equation}\label{eq:measurement}
 \gamma(t)=\E[\Lambda\,\omega_N^{-Kt}]=\frac14 C_{fg}(t).
\end{equation}
One factor $1/2$ comes from the control and the other from writing
the match indicator as $(1+\sigma f(x)g(y))/2$. For $r$ independent
runs the product now has mean $(C_{fg}(t)/4)^r$, which vanishes at zero correlation.

\section{Classical decoding}\label{sec:decoder}

Each run of the measurement of \cref{sec:fourier} (\cref{fig:circuit})
returns a sample
$(K,\Lambda)$ with $K\in\Z_N$ and $\Lambda\in\{1,-1,\ii,-\ii\}$. We call
$\Lambda\omega_N^{-Kt}$ the \emph{weighted phase} at $t$ and its mean
$\gamma(t)$, given by \eqref{eq:measurement}, the \emph{score}.
One sample costs $O(1)$ queries and $O(n^2)$ gates, including the
Fourier transform.

The decoder has to find the shift $s$ at which $|\gamma(t)|$ is
large. We first fix $f,g$.
\Cref{sec:scan} scans all shifts. \Cref{sec:sieve} presents a faster
sieve, and \cref{sec:plan,sec:table,sec:quantum,sec:cost,sec:time}
analyze it. 

\subsection{Naively scanning all shifts}\label{sec:scan}

The simplest decoder scores every shift. Store $m$ independent
measurements in $\mathcal T$, counting repetitions. Return a shift
maximizing the magnitude of the \emph{table score}
\begin{equation}\label{eq:empirical}
 \gamma_{\mathcal T}(t)=\frac{1}{m}\sum_{(K,\Lambda)\in\mathcal T}
       \Lambda\omega_N^{-Kt},
 \qquad t=0,\ldots,N-1 .
\end{equation}

Suppose $|\gamma(s)|\ge\alpha$ and $|\gamma(t)|\le\alpha/2$ for
$t\ne s$, with $\alpha>0$ known. Then accuracy $\alpha/8$ at every shift
suffices, since the table score then has magnitude at least $7\alpha/8$
at $s$ and at most $5\alpha/8$ at every other shift. To reach this
accuracy, note that the real and imaginary parts of each summand lie in
$[-1,1]$. Hoeffding's inequality for the two parts and a union bound
over the shifts give, for every $\varepsilon>0$,
\begin{equation}\label{eq:concentration}
 \Prb\!\left\{\max_t|\gamma_{\mathcal T}(t)-\gamma(t)|>\varepsilon\right\}
 \le 4N\exp(-m\varepsilon^2/4).
\end{equation}
For any fixed $c>0$, take $\varepsilon=\alpha/8$ and
$m=\lceil C n/\alpha^2\rceil$ with $C$ sufficiently large depending on $c$.
The failure probability is then at most $2^{-cn}$. With $O(1)$ queries
per measurement and $2^n$ sums of $m$ terms,
\[
 Q_{\rm scan}=O_c(n/\alpha^2),\qquad
 T_{\rm scan}\le 2^n m\,\poly(n)=\tO(2^n/\alpha^2).
\]
For constant $\alpha$, $O(n)$ measurements suffice. The exponential cost
comes from testing shifts one by one.

\subsection{The pairing sieve}\label{sec:sieve}

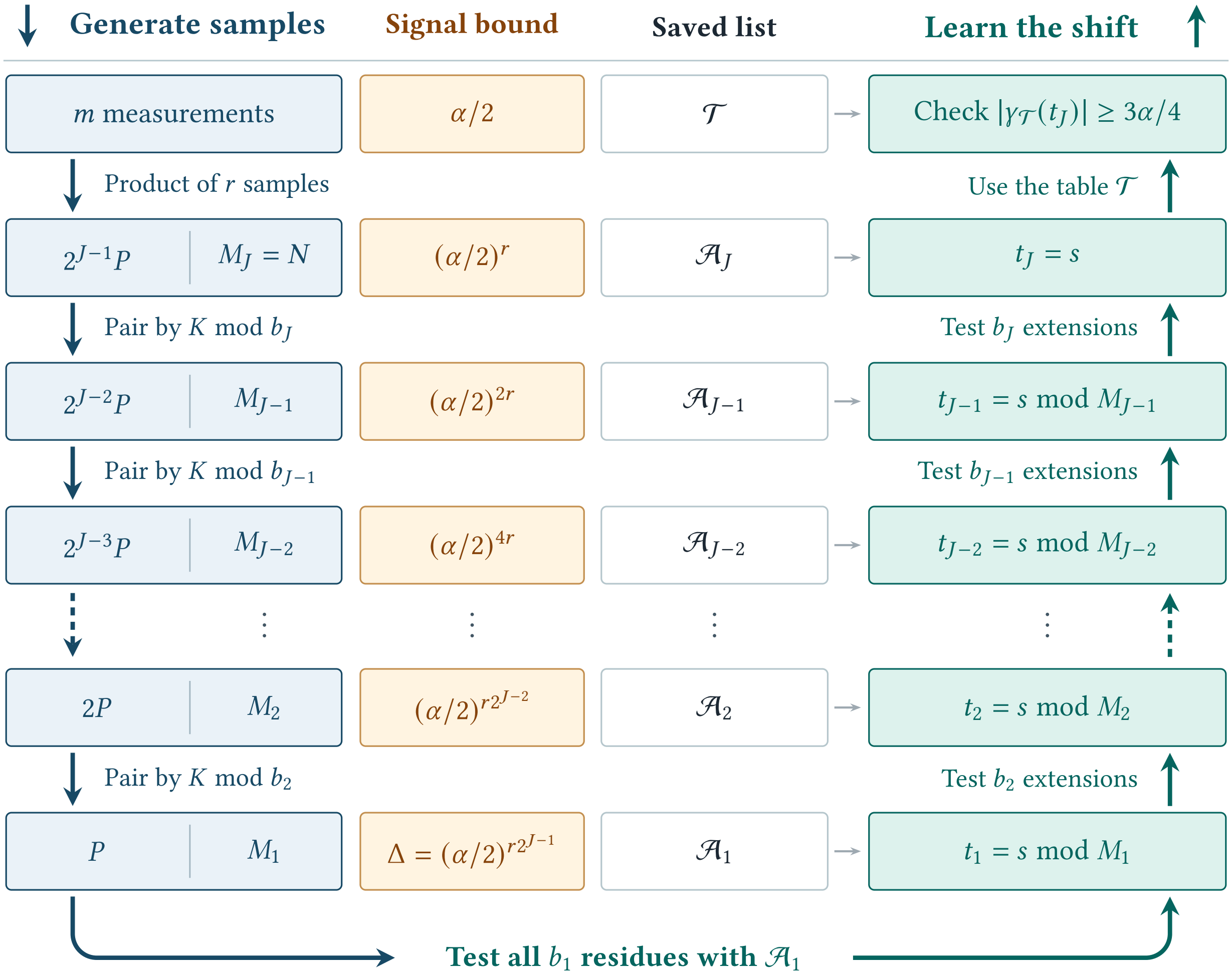
\begin{figure}[!t]
\centering
\definecolor{svSignal}{HTML}{86430B}
\definecolor{svSand}{HTML}{FFF4E1}
\definecolor{svGold}{HTML}{C38F4F}
\begin{tikzpicture}[x=1pt,y=1pt,>=Stealth,inner sep=0pt,outer sep=0pt,
  every node/.style={text=ink,font=\normalsize},
  heading/.style={font=\bfseries},
  pass/.style={font=\large\bfseries},
  cell/.style={minimum height=29pt,line width=.6pt,rounded corners=2pt,
    draw=svLine,fill=white},
  build/.style={cell,minimum width=126pt,draw=svBuild,fill=svBlue,text=svBuild},
  bound/.style={cell,minimum width=84pt,draw=svGold,fill=svSand,text=svSignal},
  pool/.style={cell,minimum width=85pt},
  residue/.style={cell,minimum width=134pt,draw=svKeep,fill=svMint,text=svKeep},
  down/.style={-{Stealth[length=7pt,width=7pt]},draw=svBuild,line width=1.65pt},
  up/.style={-{Stealth[length=7pt,width=7pt]},draw=svKeep,line width=1.65pt},
  use/.style={-{Stealth[length=4pt]},draw=rulegray,line width=.8pt},
  make/.style={text=svBuild,font=\small},
  learn/.style={text=svKeep,font=\small}]
 \draw[down] (9,41)--(9,25);
 \node[pass,text=svBuild] at (73,33) {Generate samples};
 \node[heading,text=svSignal] at (176,33) {Signal bound};
 \node[heading] at (267,33) {Saved list};
 \node[pass,text=svKeep] at (386,33) {Learn the shift};
 \draw[up] (448,25)--(448,41);
 \draw[svLine,line width=.55pt] (0,20)--(460,20);
 \node[build] at (64,0) {$m$ measurements};
 \node[bound] at (176,0) {$\alpha/2$};
 \node[pool] at (267,0) {$\mathcal T$};
 \draw[use] (312,0)--(322,0);
 \node[residue] at (392,0) {Check $|\gamma_{\mathcal T}(t_J)|\ge 3\alpha/4$};
 \foreach \Y/\indexval/\amount/\signalval/\answer in
   {-54/J/{2^{J-1}P}/{(\alpha/2)^r}/{t_J=s},
    -108/{J-1}/{2^{J-2}P}/{(\alpha/2)^{2r}}/{t_{J-1}=s\bmod M_{J-1}},
    -162/{J-2}/{2^{J-3}P}/{(\alpha/2)^{4r}}/{t_{J-2}=s\bmod M_{J-2}},
    -223/2/{2P}/{(\alpha/2)^{r2^{J-2}}}/{t_2=s\bmod M_2},
    -277/1/{P}/{\Delta=(\alpha/2)^{r2^{J-1}}}/{t_1=s\bmod M_1}} {
    \node[build] at (64,\Y) {};
    \node[text=svBuild] at (35,\Y) {$\amount$};
    \draw[svBuild!40,line width=.55pt] (70,\Y-10)--(70,\Y+10);
    \node[pool] at (267,\Y) {$\mathcal A_{\indexval}$};
    \ifnum\Y=-54
      \node[text=svBuild] at (98,\Y) {$M_J=N$};
    \else
      \node[text=svBuild] at (98,\Y) {$M_{\indexval}$};
    \fi
    \node[bound] at (176,\Y) {$\signalval$};
    \node[residue] at (392,\Y) {$\answer$};
    \draw[use] (312,\Y)--(322,\Y);
 }
 \foreach \Y/\op/\test in
   {0/{Product of $r$ samples}/{Use the table $\mathcal T$},
    -54/{Pair by $K\bmod b_J$}/{Test $b_J$ extensions},
    -108/{Pair by $K\bmod b_{J-1}$}/{Test $b_{J-1}$ extensions},
    -223/{Pair by $K\bmod b_2$}/{Test $b_2$ extensions}} {
    \draw[down] (26,\Y-17)--(26,\Y-37);
    \node[make,anchor=west] at (38,\Y-27) {\op};
    \draw[up] (438,\Y-37)--(438,\Y-17);
    \node[learn,anchor=east] at (426,\Y-27) {\test};
 }
 \draw[down,dash pattern=on 3pt off 2.4pt] (26,-180)--(26,-204);
 \draw[up,dash pattern=on 3pt off 2.4pt] (438,-204)--(438,-180);
 \foreach \X in {98,176,267,392}
   {\node[text=svText,font=\large] at (\X,-189) {$\vdots$};}
 \draw[down,rounded corners=9pt] (26,-294)--(26,-317)--(147,-317);
 \node[text=svKeep,font=\bfseries] at (233,-317) {Test all $b_1$ residues with $\mathcal A_1$};
 \draw[up,rounded corners=9pt] (319,-317)--(438,-317)--(438,-294);
\end{tikzpicture}
\caption{Workflow of the pairing sieve. Steps 1--3 generate samples from top to bottom on the left. Step 4 recovers $s$ from bottom to top on the right.
The blue counts assume that every sample finds a partner. We save
every sample that reaches $M_i$ in $\mathcal A_i$ and use this list
for all $b_i$ tests. The gold column gives lower bounds on the measured
peak $|\gamma_{\mathcal T}(s)|$ and, after Product, on the reference
magnitudes $|\gamma_i(s\bmod M_i)|$ defined in \cref{sec:quantum}.}
\label{fig:chain}
\end{figure}

The sieve tests many shifts with one score. Call $(K,\Lambda)$ with
$K\in\Z_M$ and $|\Lambda|=1$ a \emph{sample at modulus $M$}. Its
weighted phase $\Lambda\omega_M^{-Kt}$ depends only on $t\bmod M$.
Take two samples at modulus $bM$ whose frequencies agree modulo $b$.
Multiplying one weighted phase by the conjugate of the other gives the
factor
\[
 \omega_{bM}^{-(K_1-K_2)t}=\omega_M^{-[(K_1-K_2)/b]t}.
\]
It is the same at $t,t+M,\ldots,t+(b-1)M$, so the result is the weighted
phase of a sample at modulus $M$. We call this operation \emph{pairing}.
Repeating it gives samples at smaller and smaller moduli, and we save
the list obtained at each modulus. We then learn $s$ in the opposite
order, one block of bits at a time (\cref{fig:chain}).

When we reduce the modulus, several shifts contribute to the same
residue. To control their combined effect, we assume a stronger
separation than in \cref{sec:scan}. For a known constant $\alpha>0$
and an integer parameter $\ell\le\sqrt n$ tending to infinity, suppose
\begin{equation}\label{eq:isolation}
 |\gamma(s)|\ge\alpha,\qquad
 \max_{t\ne s}|\gamma(t)|\le 2^{-\ell}.
\end{equation}

\lead{Blocks and moduli}
Split the $n$ bits of $s$ from low to high into
$J=\lfloor(\log\ell)/2\rfloor$ blocks of lengths differing by at most
one. Block $i$ has $b_i$ possible values. The first $i$ blocks, up to
\emph{level} $i$, specify $s\bmod M_i$, where
\begin{equation}\label{eq:moduli}
 M_0=1,\qquad M_i=b_iM_{i-1},\qquad
 M_J=N,\qquad B=\max_i b_i .
\end{equation}
We will test about $2^{n/J}$ candidates per block. Increasing $J$
reduces this number, but each extra round of pairing squares the lower
bound on the signal. Our choice gives $2^J\le\sqrt\ell$. For large $n$,
$J\ge2$.

\begin{figure}[!t]
\begin{procedureblock}{Pairing sieve}\label[algorithm]{alg:sieve}
\begin{algorithmic}
\Require Lower bound $\alpha$ on the peak, parameters $m,r,J$ as in the text and $P$ from \eqref{eq:poolsize}.
\State \textbf{Step 1. Measurement.} Store $m$ independent samples $(K,\Lambda)$ in $\mathcal T$.
\State \textbf{Step 2. Product.} Form $\mathcal A_J$ from $2^{J-1}P$ Products, each using $r$ fresh draws from $\mathcal T$ with replacement.
\State \textbf{Step 3. Pairing.} Choose the moduli by \eqref{eq:moduli}.
\For{$i=J,J-1,\ldots,2$}
  \State Group $\mathcal A_i$ by $K\bmod b_i$ and shuffle each bucket independently.
  \State Pair consecutive samples by \eqref{eq:pair}, skipping the last in each odd bucket. Save the outputs in $\mathcal A_{i-1}$.
\EndFor
\State \textbf{Step 4. Recovery.} Set $t_0=0$.
\For{$i=1,\ldots,J$}
  \State Use $\mathcal A_i$ to choose a maximizer $t_i$ of $|\gamma_{\mathcal A_i}(t)|$ among \eqref{eq:children}.
\EndFor
\State Return $t_J$ if $|\gamma_{\mathcal T}(t_J)|\ge3\alpha/4$, and report failure otherwise.
\end{algorithmic}
\end{procedureblock}
\end{figure}

\lead{Step 1. Measurement}
Run the measurement of \cref{sec:fourier} independently $m$ times.
Store the resulting samples $(K,\Lambda)$ in a table $\mathcal T$, as in
\cref{sec:scan}. For failure probability at most $2^{-cn}$, choose $m$ to be a sufficiently large multiple of $n2^{2\ell}$ (\cref{sec:table}). All further
steps are classical and use only $\mathcal T$.

\lead{Step 2. Product of $r$ samples}
Draw $r=\lceil n/\ell\rceil$ samples independently and uniformly from
$\mathcal T$ with replacement. Combine the draws
$(K_1,\Lambda_1),\ldots,(K_r,\Lambda_r)$ into one sample at modulus $N$,
called a \emph{Product},
\[
 K=K_1+\cdots+K_r\pmod N,\qquad
 \Lambda=\Lambda_1\cdots\Lambda_r.
\]
This multiplies the weighted phases. Given $\mathcal T$, the resulting
phase has mean $\gamma_{\mathcal T}(t)^r$. For $t\ne s$, raising the bound in
\eqref{eq:isolation} to the same power gives $2^{-r\ell}\le 1/N$. We
take the smallest $r$ satisfying this inequality since a larger power
also weakens the peak. This Product step is related to Lyubashevsky's
method~\cite{lyubashevsky} of generating more examples for
BKW~\cite{bkw} by combining random subsets of the original examples.

Make $2^{J-1}P$ Products and save them in a list $\mathcal A_J$.
Use fresh draws for each Product so that they are independent given
$\mathcal T$. If every sample finds a partner in the following, the $J-1$ rounds of
pairing will leave $P$ samples. We determine $P>B$ in \cref{sec:cost}.

\lead{Step 3. Pairing one level at a time}
Work down from $M_J=N$ to $M_1$.
For $i=J,\ldots,2$, place the samples in $\mathcal A_i$ into
$b_i$ buckets according to $K\bmod b_i$.
Shuffle each bucket independently and pair consecutive samples,
leaving the last one unpaired if the bucket has odd size.
Each pair gives one sample at $M_{i-1}$,
\begin{equation}\label{eq:pair}
 K'=(K_1-K_2)/b_i\bmod M_{i-1},\qquad
 \Lambda'=\Lambda_1\overline{\Lambda_2}.
\end{equation}
Save the outputs from all buckets in $\mathcal A_{i-1}$ and use this
list for the next round. Keep every list for Step~4.

We now count the samples that reach $M_i$. To get the next list size,
subtract one
from $|\mathcal A_i|$ for each bucket of odd size and divide the result
by two. Each round therefore halves the shortfall
$2^{i-1}P-|\mathcal A_i|$ and adds at most $B/2$. Since
$B/2+B/4+\cdots<B$, starting with $2^{J-1}P$ Products gives
\begin{equation}\label{eq:counts}
 2^{i-1}P-B\le|\mathcal A_i|\le 2^{i-1}P\qquad(1\le i\le J).
\end{equation}
In particular, at least $P-B$ samples reach $M_1$.

\lead{Step 4. Recovering the shift in reverse order}
Read the lists in the order $\mathcal A_1,\ldots,\mathcal A_J$, learning
one more block of $s$ from each. At level $i$ we give a candidate
$t\in\Z_{M_i}$ the \emph{list score}
\begin{equation}\label{eq:pool}
 \gamma_{\mathcal A_i}(t)=\frac{1}{|\mathcal A_i|}
 \sum_{(K,\Lambda)\in\mathcal A_i}\Lambda\omega_{M_i}^{-Kt}.
\end{equation}
We show in \cref{sec:plan,sec:table,sec:quantum,sec:cost} that, with high probability, its
magnitude is largest at $t=s\bmod M_i$ at every level. Set $t_0=0$. For
$i=1,\ldots,J$, extend $t_{i-1}$ by one block. If
$t_{i-1}=s\bmod M_{i-1}$, the only possible values of $s\bmod M_i$ are
\begin{equation}\label{eq:children}
 t_{i-1}+hM_{i-1},\qquad 0\le h<b_i .
\end{equation}
At $M_1$ these are all $b_1$ residues since $M_0=1$.
Score the $b_i$ candidates on the same list $\mathcal A_i$
and take a $t_i$ maximizing $|\gamma_{\mathcal A_i}(t)|$.
After $\sum_i b_i$ tests we reach $M_J=N$ and have a candidate
for the entire shift.

Finally, use the original table $\mathcal T$ to check $t_J$.
Return $t_J$ if $|\gamma_{\mathcal T}(t_J)|\ge 3\alpha/4$ and report
failure otherwise.

\subsection{Four scores: the plan of the analysis}\label{sec:plan}

Step~4 selects the candidate with the largest list score at every
level. To show that this is the correct residue $s_i=s\bmod M_i$, we
use four scores. Each is a mean of weighted phases. A subscript, where
present, names the source of the samples.

\begin{description}[leftmargin=1.55em,labelindent=0pt,itemsep=3pt]
\item[True score.]
$\gamma(t)$ is the score \eqref{eq:measurement}, the mean weighted phase
of one measurement. It satisfies the separation \eqref{eq:isolation} by
assumption.
\item[Table score.]
$\gamma_{\mathcal T}(t)$ is the average \eqref{eq:empirical} over the $m$
measurements in the table $\mathcal T$.
\item[Reference score.]
$\gamma_i(t)$ is the mean weighted phase of a \emph{reference sample}
at $M_i$. \Cref{sec:quantum} defines it from $\mathcal T$ alone as the
output of Steps~2 and~3 when each pair has independent inputs.
\item[List score.]
$\gamma_{\mathcal A_i}(t)$ is the average \eqref{eq:pool} over the saved
list $\mathcal A_i$.
\end{description}

Each score leads to the next,
\[
 \underset{\text{true}}{\gamma}
 \ \xrightarrow{\ \text{$m$ measurements}\ }\
 \underset{\text{table}}{\gamma_{\mathcal T}}
 \ \xrightarrow{\ \text{determined by $\mathcal T$}\ }\
 \underset{\text{reference}}{\gamma_i}
 \ \xrightarrow{\ \text{at least $P-B$ samples}\ }\
 \underset{\text{list}}{\gamma_{\mathcal A_i}}\, .
\]
The first and the third arrow are estimates. The number $m$ of
measurements controls the error of the first. The parameter $P$, which
fixes the sizes of the lists, controls the error of the third. The
second arrow involves no randomness, because the table determines the
reference scores. With $\Delta=(\alpha/2)^{r2^{J-1}}$, we prove one
statement for each arrow,
\begin{align}
 &\text{Table, with $m=O_c(n2^{2\ell})$}
   && \max_{t\in\Z_N}|\gamma_{\mathcal T}(t)-\gamma(t)|\le 2^{-\ell}/100,
   \label{eq:uniform}\\
 &\text{Reference scores}
   && |\gamma_i(s_i)|\ge\Delta,\qquad
      \max_{t\ne s_i}|\gamma_i(t)|\le\Delta/4,
   \label{eq:gap}\\
 &\text{Lists, with $P$ as in \eqref{eq:poolsize}}
   && \max_{i,t}|\gamma_{\mathcal A_i}(t)-\gamma_i(t)|\le\Delta/8 .
   \label{eq:listacc}
\end{align}
The last two statements refer to all levels $1\le i\le J$.
\Cref{sec:table} shows that \eqref{eq:uniform} holds with probability at
least $1-2^{-(c+2)n}$. \Cref{sec:quantum} shows that \eqref{eq:uniform}
implies \eqref{eq:gap} for large $n$. \Cref{sec:cost} shows that, for
every table, \eqref{eq:listacc} holds with conditional probability at
least $1-2^{-(c+2)n}$. \Cref{sec:time} bounds the running time and
states the result as \cref{prop:isolated}.

When \eqref{eq:gap} and \eqref{eq:listacc} hold, Step~4 selects $s_i$ at
every level, because the list scores then separate the correct residue
from all the others,
\[
 \bigl|\gamma_{\mathcal A_i}(s_i)\bigr|
 \ge \Delta-\frac{\Delta}{8}=\frac{7\Delta}{8},
 \qquad
 \max_{t\ne s_i}\bigl|\gamma_{\mathcal A_i}(t)\bigr|
 \le\frac{\Delta}{4}+\frac{\Delta}{8}=\frac{3\Delta}{8}.
\]

\subsection{The table score and the number of measurements}\label{sec:table}

The assumption \eqref{eq:isolation}
separates the peak from the other true scores on the scale of
$2^{-\ell}$. The table has to preserve this separation, so we ask for
the accuracy $2^{-\ell}/100$ in \eqref{eq:uniform}. For large $n$,
\eqref{eq:uniform} and \eqref{eq:isolation} then give
\begin{equation}\label{eq:tablegap}
 |\gamma_{\mathcal T}(s)|\ge\alpha-2^{-\ell}/100\ge\alpha/2,\qquad
 \max_{t\ne s}|\gamma_{\mathcal T}(t)|\le 2^{-\ell}+2^{-\ell}/100\le 2^{1-\ell}.
\end{equation}
This is all that \cref{sec:quantum} uses about the table.

To find the number of measurements, apply \eqref{eq:concentration}
with $\varepsilon=2^{-\ell}/100$, so that
$\varepsilon^2/4=2^{-2\ell}/40000$. The probability that any table
error exceeds $2^{-\ell}/100$ is at most
$4N\exp(-m2^{-2\ell}/40000)$.
To make this at most $2^{-(c+2)n}$ it suffices to take
\[
 \frac{m2^{-2\ell}}{40000}\ge\ln(4N)+(c+2)n\ln 2
 =\bigl((c+3)n+2\bigr)\ln2 .
\]
The right side is at most $(c+4)n$, so any
$m\ge40000(c+4)\,n2^{2\ell}$ suffices. Thus the choice of $m$ in Step~1
gives \eqref{eq:uniform} with probability at least $1-2^{-(c+2)n}$, and
$m=O_c(n2^{2\ell})$.

Each measurement costs $O(1)$ queries, so the number of queries is also
$O_c(n2^{2\ell})$. With $\ell=\lfloor\sqrt n\rfloor$, this gives
$2^{O(\sqrt n)}$ quantum queries.

\subsection{The reference scores and the signal at each level}\label{sec:quantum}

Fix a table $\mathcal T$ satisfying \eqref{eq:tablegap}. We define the
reference scores and prove \eqref{eq:gap}. No failure probability
enters here, because the table determines the reference scores.

\lead{Reference samples}
To track the signal, we define one
reference sample at each modulus $M_i$. Write $\gamma_i(t)$ for its
mean weighted phase. At $M_J=N$ the reference sample is one Product.
Its weighted phase is the product of the weighted phases of its $r$
draws from $\mathcal T$. The draws are independent, and each weighted
phase has mean $\gamma_{\mathcal T}(t)$ by \eqref{eq:empirical}. The mean of
the product is the product of the means, so
\begin{equation}\label{eq:power}
 \gamma_i(t)=\E[\Lambda\omega_{M_i}^{-Kt}],
 \qquad \gamma_J(t)=\gamma_{\mathcal T}(t)^r.
\end{equation}
To obtain a reference sample at $M_{i-1}$, choose a bucket $u$ with
probability $p_u=\Prb\{K\bmod b_i=u\}$ for a reference sample at $M_i$.
Draw two independent reference samples at $M_i$ conditioned on this
bucket and apply \eqref{eq:pair}. This defines the reference sample at
every modulus, from $M_J$ down to $M_1$, in terms of $\mathcal T$
alone. It is what one pairing returns when the inputs are independent
and the bucket is drawn with probability $p_u$. The algorithm itself
pairs the available samples without knowing the $p_u$.

\Needspace{6\baselineskip}
\begin{lemma}[Scores after one pairing]\label[lemma]{lem:pair}
For $2\le i\le J$ and $t\in\Z_{M_{i-1}}$, $\gamma_{i-1}(t)$ is real,
nonnegative and satisfies
\begin{equation}\label{eq:bounds}
 \max_{0\le h<b_i}|\gamma_i(t+hM_{i-1})|^2
       \ \le\ \gamma_{i-1}(t)\ \le\
       \left(\sum_{h=0}^{b_i-1}|\gamma_i(t+hM_{i-1})|^2\right)^{1/2}.
\end{equation}
\end{lemma}
\begin{proof}
Let $(K,\Lambda)$ be a reference sample at $M_i$ and write
$z_u=\E[\Lambda\omega_{M_i}^{-Kt}\ind\{K\bmod b_i=u\}]$ for the
contribution of bucket $u$. The weighted phase has modulus one, so
$|z_u|\le\Prb\{K\bmod b_i=u\}=p_u$. For $p_u>0$ the conditional mean
is $z_u/p_u$. As shown at the start of \cref{sec:sieve}, the weighted
phase of the sample in \eqref{eq:pair} is the first weighted phase times
the conjugate of the second. Given the bucket $u$, the two are
independent with mean $z_u/p_u$, so this product has mean
$|z_u/p_u|^2$. Bucket $u$ is chosen with probability $p_u$, so
\begin{equation}\label{eq:pairmean}
 \gamma_{i-1}(t)=\sum_{u:p_u>0}p_u\left|\frac{z_u}{p_u}\right|^2
            =\sum_{u:p_u>0}\frac{|z_u|^2}{p_u}.
\end{equation}
In particular, $\gamma_{i-1}(t)$ is real and nonnegative. Next we
express the scores at $M_i$ through the $z_u$. Since
$\omega_{M_i}^{M_{i-1}}=\omega_{b_i}$, every sample in bucket $u$
satisfies
\[
 \omega_{M_i}^{-K(t+hM_{i-1})}
 =\omega_{M_i}^{-Kt}\,\omega_{b_i}^{-Kh}
 =\omega_{M_i}^{-Kt}\,\omega_{b_i}^{-uh}.
\]
Changing $t$ to $t+hM_{i-1}$ thus multiplies the phase in bucket $u$ by
$\omega_{b_i}^{-uh}$. Splitting the mean in \eqref{eq:power} by bucket
gives
\[
 \gamma_i(t+hM_{i-1})=\sum_{u=0}^{b_i-1}z_u\,\omega_{b_i}^{-uh},
 \qquad 0\le h<b_i .
\]
We call these $b_i$ residues modulo $M_i$ the \emph{extensions} of $t$.
Their scores are the discrete Fourier transform of the $z_u$, so
Parseval's identity gives
$\sum_h|\gamma_i(t+hM_{i-1})|^2=b_i\sum_u|z_u|^2$.

For the lower bound, the triangle inequality gives
$|\gamma_i(t+hM_{i-1})|\le\sum_u|z_u|$ for every $h$. Write
$|z_u|$ as $\sqrt{p_u}\cdot|z_u|/\sqrt{p_u}$ when $p_u>0$, and note
that $z_u=0$ when $p_u=0$. The Cauchy--Schwarz inequality, $\sum_u p_u=1$
and \eqref{eq:pairmean} then give
\[
 |\gamma_i(t+hM_{i-1})|^2\le\Bigl(\sum_u|z_u|\Bigr)^2
 \le\Bigl(\sum_u p_u\Bigr)\sum_{u:p_u>0}\frac{|z_u|^2}{p_u}
 =\gamma_{i-1}(t).
\]
For the upper bound, $|z_u|\le p_u$ gives $|z_u|^2/p_u\le|z_u|$ in
every term of \eqref{eq:pairmean}, and hence
$\gamma_{i-1}(t)\le\sum_u|z_u|$. The Cauchy--Schwarz inequality for
$b_i$ terms and Parseval's identity now give
\begin{equation}\label{eq:contract}
 \gamma_{i-1}(t)^2\le\left(\sum_u|z_u|\right)^2
 \le b_i\sum_u|z_u|^2=\sum_{h=0}^{b_i-1}|\gamma_i(t+hM_{i-1})|^2 .\qedhere
\end{equation}
\end{proof}

\lead{From one level to the next}
Every residue modulo $M_i$ is an extension of exactly one residue
modulo $M_{i-1}$, the one to which it reduces. The extensions of
$s_{i-1}$ therefore include $s_i$, so the lower bound in
\eqref{eq:bounds} at $t=s_{i-1}$ is at least $|\gamma_i(s_i)|^2$. The
extensions of the other residues are disjoint and all differ from
$s_i$. Summing \eqref{eq:contract} over these residues thus counts
every wrong residue modulo $M_i$ at most once. This gives
\begin{equation}\label{eq:two-recursions}
 |\gamma_{i-1}(s_{i-1})|\ge|\gamma_i(s_i)|^2,\qquad
 \sum_{t\ne s_{i-1}}|\gamma_{i-1}(t)|^2\le\sum_{t\ne s_i}|\gamma_i(t)|^2.
\end{equation}
Each sum runs over the wrong residues at its own modulus.

\lead{The peak}
Apply the first inequality at levels $J,J-1,\ldots,i+1$. Each step
squares the bound. Since $|\gamma_{\mathcal T}(s)|\ge\alpha/2$ by
\eqref{eq:tablegap}, we have
$|\gamma_J(s)|=|\gamma_{\mathcal T}(s)|^r\ge(\alpha/2)^r$ by
\eqref{eq:power}, and
\[
 |\gamma_i(s_i)|\ge|\gamma_J(s)|^{2^{J-i}}
 \ge(\alpha/2)^{r2^{J-i}}\ge(\alpha/2)^{r2^{J-1}}=\Delta
 \qquad(1\le i\le J),
\]
as in the signal column of \cref{fig:chain}. The last inequality holds
because $\alpha/2<1$. This is the first part of \eqref{eq:gap}.

\lead{The competitors}
The second inequality in \eqref{eq:two-recursions} shows that the sum of
squared magnitudes over the wrong residues can only decrease as the
modulus shrinks. The largest squared magnitude at a wrong residue is at
most this sum, and the sum is largest at $M_J=N$, where
\eqref{eq:power} applies and there are fewer than $N$ terms,
\[
 \max_{t\ne s_i}|\gamma_i(t)|^2\le\sum_{t\ne s_i}|\gamma_i(t)|^2
 \le\sum_{t\ne s}|\gamma_J(t)|^2
 =\sum_{t\ne s}|\gamma_{\mathcal T}(t)|^{2r}
 \le N\Bigl(\max_{t\ne s}|\gamma_{\mathcal T}(t)|\Bigr)^{2r}.
\]
We want every wrong score to have magnitude at most $\Delta/4$, that
is, the right side to be at most $\Delta^2/16$. Taking
square roots and then $r$th roots gives a condition on the table,
\[
 \max_{t\ne s}|\gamma_{\mathcal T}(t)|
 \le\left(\frac{\Delta}{4\sqrt N}\right)^{1/r}.
\]
The $r$th root is why accuracy on the scale of $2^{-\ell}$ suffices in
\cref{sec:table}, even though $\Delta$ is much smaller. By
\eqref{eq:tablegap} the left side is at most $2^{1-\ell}$, so the
condition holds if $2^{1-\ell}$ is at most the right side. Raising both
sides to the power $r$, this means
\begin{equation}\label{eq:separation}
 \sqrt N\,(2^{1-\ell})^r\le\Delta/4.
\end{equation}

\lead{The choice of $r$ and $J$}
Recall from \cref{sec:sieve} that
\begin{equation}\label{eq:schedule}
 r=\lceil n/\ell\rceil,\qquad
 J=\lfloor(\log\ell)/2\rfloor,\qquad B=2^{\lceil n/J\rceil}.
\end{equation}
Here $B$ counts the values of a longest block. The choice $r\ge n/\ell$
offsets the factor $\sqrt N$ on the left, while $2^J\le\sqrt\ell$ limits
the loss from repeated squaring on the right. On the left,
$r(\ell-1)\ge n-n/\ell\ge 3n/4$ for $\ell\ge4$, so
\begin{equation}\label{eq:smalltail}
 \sqrt N\,(2^{1-\ell})^r=2^{n/2-r(\ell-1)}\le 2^{n/2-3n/4}=2^{-n/4}.
\end{equation}
On the right, $r\le n/\ell+1\le 2n/\ell$ and $2^{J-1}\le\sqrt\ell/2$.
For fixed $\alpha\in(0,1)$ this gives
\begin{equation}\label{eq:strength}
 \log(1/\Delta)=2^{J-1}r\log(2/\alpha)
 \le\frac{n}{\sqrt\ell}\log(2/\alpha)
 =O_\alpha(n/\sqrt\ell)=o(n).
\end{equation}
Hence $\log(4/\Delta)\le n/4$ for sufficiently large $n$, which means
$2^{-n/4}\le\Delta/4$. Together with \eqref{eq:smalltail} this proves
\eqref{eq:separation}, and with it the second part of \eqref{eq:gap}.

\subsection{The list scores and the number of Products}\label{sec:cost}

Fix the measured table $\mathcal T$, and with it the reference scores.
We now prove \eqref{eq:listacc} and determine the number of Products
made in Step~2. We start with $|\mathcal A_J|=2^{J-1}P$ Products and keep at
least $P-B$ samples at each level by \eqref{eq:counts}. It remains to
choose $P$ so that all the saved lists give the accuracy $\Delta/8$.

\lead{Dependence between the pairs}
With independent reference
samples, the estimate behind \eqref{eq:concentration}, taken with
$\varepsilon=\Delta/8$ and a union bound over all residues, would give
the required accuracy with $O_c(n/\Delta^2)$ samples per list. The
Products in $\mathcal A_J$ are such samples, but the lists below it are
not. In Step~3, a bucket with $n_u$ inputs contributes
$\lfloor n_u/2\rfloor$ outputs, one for every two inputs. If $n_u$ is
odd, one input is left over and discarded, so even the size of the next
list is random. The counts $n_u$ add up to the size of the list, so the
numbers of pairs in different buckets can be dependent.

This dependence is hard to analyze directly. It builds up from round to
round, since the outputs of each round are the inputs of the next. We
therefore do not analyze pairing itself. In the proof we replace it, one
round at a time, by an experiment with fair coins whose outputs are
independent reference samples, so that the estimate above applies. The
replacement costs a factor in the failure probability, which we absorb
by taking $P$ larger by a factor of order $B$.

We first compare one round. Both experiments start with a fixed number
of independent reference samples at $M_i$, at most $|\mathcal A_J|$, and
form the next list at $M_{i-1}$. Label each sample by its bucket
$K\bmod b_i$. We keep repetitions and ignore the order, since we shuffle
each bucket afresh.

\begin{description}[leftmargin=1.55em,labelindent=0pt,itemsep=3pt]
\item[Pairing.]
Shuffle each bucket and pair consecutive samples as in \cref{alg:sieve},
discarding the last sample of each odd bucket.
Given the labels, the samples in each bucket are independent draws from
the reference distribution conditioned on that bucket. Since the pairs
use disjoint inputs, their outputs are independent given the labels.
\item[Coins.]
Keep only the labels and toss a fair coin independently for each one.
For each head, draw two fresh independent reference samples at $M_i$
conditioned on that bucket and pair them. On average this gives one
output for every two inputs, as pairing does. We use this experiment
only in the proof.
\end{description}

We use coins because their outputs are independent. The coins select
positions independently of the labels, so the selected labels are still
independent with probabilities $p_u$, and each head contributes a fresh
pair from its bucket. Given the number of heads, the outputs are
therefore that many independent reference samples at $M_{i-1}$, and the
results of \cref{sec:quantum} on the reference scores apply to them.
Pairing, in contrast, always returns $\lfloor n_u/2\rfloor$ outputs
from a bucket with $n_u$ inputs. The next lemma shows that no event is
much more likely with pairing than with coins.

\begin{lemma}[One round of pairing]\label[lemma]{lem:coins}
Suppose the inputs are independent reference samples as above. Then for
any event $E$ on the output list,
\begin{equation}\label{eq:coinone}
 \Prb_{\rm pair}(E)\le (|\mathcal A_J|+1)^{b_i}\,\Prb_{\rm coins}(E).
\end{equation}
\end{lemma}
\begin{proof}
Fix the input labels. If bucket $u$ contains $n_u$ samples, pairing gives
$\lfloor n_u/2\rfloor$ outputs there. With coins, the number of heads in
this bucket equals $k$ with probability $2^{-n_u}\binom{n_u}{k}$. These
$n_u+1$ probabilities add up to one, and the largest belongs to
$k=\lfloor n_u/2\rfloor$. It is therefore at least the average,
$1/(n_u+1)$. The buckets use independent coins, so the probability that
every bucket gives exactly as many outputs as pairing is
\begin{equation}\label{eq:coinmatch}
 \prod_{u=0}^{b_i-1}2^{-n_u}\binom{n_u}{\lfloor n_u/2\rfloor}
 \ge \prod_{u=0}^{b_i-1}\frac{1}{n_u+1}
 \ge (|\mathcal A_J|+1)^{-b_i}.
\end{equation}
The last inequality uses $n_u\le|\mathcal A_J|$. Call this event a
\emph{coincidence}. Given the labels, pairing returns in each bucket
$\lfloor n_u/2\rfloor$ independent pairs of draws from the reference
distribution conditioned on that bucket. Given the labels and a
coincidence, so does the coin experiment, because its fresh draws do not depend on
the coins. The two output lists then have the same law,
\[
 \Prb_{\rm coins}(E\mid\text{labels},\text{coincidence})
 =\Prb_{\rm pair}(E\mid\text{labels}).
\]
This and \eqref{eq:coinmatch}
give
\begin{align*}
 \Prb_{\rm coins}(E\mid\text{labels})
 &\ge\Prb_{\rm coins}(E\cap\text{coincidence}\mid\text{labels})\\
 &=\Prb_{\rm coins}(\text{coincidence}\mid\text{labels})\,
   \Prb_{\rm coins}(E\mid\text{labels},\text{coincidence})\\
 &\ge(|\mathcal A_J|+1)^{-b_i}\,\Prb_{\rm pair}(E\mid\text{labels}).
\end{align*}
Averaging over the labels proves \eqref{eq:coinone} for any bucket
probabilities.
\end{proof}

\lead{The second round}
The inputs to the second round may be dependent, so \cref{lem:coins}
does not apply to it directly. We replace the first round before
comparing the two ways to carry out the second,
\[
 (\text{pair},\ \text{pair})
 \ \xrightarrow{\ \text{replace round 1}\ }\
 (\text{coins},\ \text{pair})
 \ \xrightarrow{\ \text{replace round 2}\ }\
 (\text{coins},\ \text{coins}).
\]
Start at $M_J$ and fix an event $E$ on the list after both rounds. For
the first replacement, fix the randomness used to shuffle in the second
round. The second round then turns each first list into one particular
second list, so we can tell from the first list alone whether $E$ will
occur. Apply \eqref{eq:coinone} to this event on the first list and
average over the shuffles. The first replacement thus costs a factor of
at most $(|\mathcal A_J|+1)^{b_J}$.

For the second replacement, the first round already uses coins.
Condition only on the number of heads, leaving the bucket labels random.
As we saw before \cref{lem:coins}, the second round now receives that
many independent reference samples at $M_{J-1}$. There are at most
$|\mathcal A_J|$ of them, so \eqref{eq:coinone} applies to the second
round. Averaging over the number of heads costs a factor of at most
$(|\mathcal A_J|+1)^{b_{J-1}}$. Together,
\[
 \Prb_{\rm pair,\,pair}(E)
 \le(|\mathcal A_J|+1)^{b_J}\,\Prb_{\rm coins,\,pair}(E)
 \le(|\mathcal A_J|+1)^{b_J+b_{J-1}}\,\Prb_{\rm coins,\,coins}(E).
\]

Continue down to $M_i$. Before each replacement all earlier rounds use
coins, so conditioning on the input count gives independent reference
samples. This count never exceeds $|\mathcal A_J|$ since each input
gives at most one head. Fixing the randomness in the later rounds again
turns the final event into an event on the list being compared.
Multiplying the factors gives, for any event $E$ on the list at $M_i$,
\begin{equation}\label{eq:coinmany}
 \Prb_{\rm pair}(E\mid\mathcal T)
 \le (|\mathcal A_J|+1)^{\sum_{j=i+1}^J b_j}\,
       \Prb_{\rm coins}(E\mid\mathcal T).
\end{equation}
Here the subscripts specify which procedure we use in every round. With
coins in every round, the list at $M_i$ consists, given its size, of
independent reference samples at $M_i$.

\lead{The number of Products}
For a fixed level $i$ and candidate $t$, let $E_{i,t}$ be the event that
the list has at least $P-B$ samples and its average weighted phase at
$t$ differs from $\gamma_i(t)$ by more than $\Delta/8$. The actual list
always meets the size condition by \eqref{eq:counts}.

In the coin experiment, condition on the list size. Below $P-B$ the
event cannot occur. Otherwise we have $k\ge P-B$ independent reference
samples, and their weighted phases at $t$ have mean $\gamma_i(t)$. The
real and imaginary parts of each weighted phase lie in $[-1,1]$. If the
average differs from $\gamma_i(t)$ by more than $\varepsilon$, then its
real or its imaginary part is off by more than $\varepsilon/\sqrt2$.
Hoeffding's inequality bounds the probability of each by
$2\exp(-k\varepsilon^2/4)$, as in \eqref{eq:concentration}. With
$\varepsilon=\Delta/8$ the exponent is $k\Delta^2/256$. Thus the
conditional probability of $E_{i,t}$ is at most
$4\exp(-(P-B)\Delta^2/256)$ for every list size. By \eqref{eq:coinmany},
\[
 \Prb_{\rm pair}(E_{i,t}\mid\mathcal T)
 \le 4\,(|\mathcal A_J|+1)^{\sum_{j=i+1}^J b_j}
     \exp\!\left(-\frac{(P-B)\Delta^2}{256}\right).
\]
Now add these bounds over all levels and candidates. Some list score is
off by more than $\Delta/8$ exactly when some $E_{i,t}$ occurs. Since
$M_{i-1}\le M_i/2$, there are $\sum_i M_i<2N$ pairs $(i,t)$, and the
exponent of $|\mathcal A_J|+1$ never exceeds $\sum_{i=2}^J b_i$. Hence
\begin{align}
 \Prb\!\left\{\max_{i,t}|\gamma_{\mathcal A_i}(t)-\gamma_i(t)|
     >\frac{\Delta}{8}\,\middle|\,\mathcal T\right\}
 &=\Prb_{\rm pair}\Bigl(\,\bigcup_{i,t}E_{i,t}\Bigm|\mathcal T\Bigr)
  \le\sum_{i,t}\Prb_{\rm pair}(E_{i,t}\mid\mathcal T)\notag\\
 &\le 8N(|\mathcal A_J|+1)^{\sum_{i=2}^J b_i}
     \exp\!\left(-\frac{(P-B)\Delta^2}{256}\right).
     \label{eq:poolerror}
\end{align}
This bound covers every candidate in Step~4, even though the saved lists
are dependent. Since $\sum_{i=2}^J b_i\le JB$, taking
logarithms shows that a failure probability of at most $2^{-(c+2)n}$
follows if
\[
 \frac{(P-B)\Delta^2}{256}
 \ge \ln(8N)+(c+2)n\ln 2+
 \underbrace{JB\ln(|\mathcal A_J|+1)}_{\text{from pairing}}.
\]
One sufficient choice is
\begin{equation}\label{eq:poolsize}
 P=\left\lceil 512(c+4)\,\frac{nB}{\Delta^2}\right\rceil,
 \qquad |\mathcal A_J|=2^{J-1}P .
\end{equation}
To check this, we bound the three terms on the right. Since $N=2^n$,
the first two add up to $((c+3)n+3)\ln2$. This is at most $(c+3)n$ for
$n\ge3$, and hence at most $(c+2)nB$ because $B\ge2$. For the third
term, \eqref{eq:poolsize} gives
$\log P=\log B+\log n+2\log(1/\Delta)+O_c(1)$, where
$\log B=\lceil n/J\rceil$. By \eqref{eq:schedule} and
\eqref{eq:strength}, $J\le\log n$ and
$\log(1/\Delta)=O_\alpha(n/\sqrt\ell)=o(n/J)$. Thus
\[
 \log(|\mathcal A_J|+1)\le J+\log P=\lceil n/J\rceil+
 O_c\bigl(J+\log n+\log(1/\Delta)\bigr)=(1+o(1))\,n/J .
\]
Multiplying this logarithm by $JB$ cancels the factor $1/J$, so
$JB\ln(|\mathcal A_J|+1)\le 2nB$ for large $n$. The right side is then
at most $(c+4)nB$. On the left, $P\ge2B$ gives $P-B\ge P/2$, and
\eqref{eq:poolsize} gives
\[
 \frac{(P-B)\Delta^2}{256}\ge\frac{P\Delta^2}{512}\ge(c+4)nB ,
\]
which is enough for all three terms. Thus \eqref{eq:listacc} holds
with probability at least $1-2^{-(c+2)n}$ given any table.

\subsection{Running time and the result}\label{sec:time}

We count the classical operations step by step.

\lead{Steps 2 and 3}
Step~2 makes $r|\mathcal A_J|$ draws from $\mathcal T$. Each new list is
at most half the size of the preceding one, so
$\sum_i|\mathcal A_i|<2|\mathcal A_J|$. This bounds the samples we
store and those entering the pairing rounds. 

\lead{Step 4}
One pass through $\mathcal A_i$ scores all $b_i$ extensions of
$t_{i-1}$. In bucket $u$, extending $t_{i-1}$ by $hM_{i-1}$ multiplies
every weighted phase by the same factor $\omega_{b_i}^{-uh}$, so
grouping the terms of \eqref{eq:pool} by bucket gives
\begin{equation}\label{eq:blockfft}
 \gamma_{\mathcal A_i}(t_{i-1}+hM_{i-1})
 =\frac1{|\mathcal A_i|}\sum_{u=0}^{b_i-1}\omega_{b_i}^{-uh}
  \sum_{\substack{(K,\Lambda)\in\mathcal A_i\\ K\bmod b_i=u}}
       \Lambda\omega_{M_i}^{-Kt_{i-1}}.
\end{equation}
The inner sum does not depend on $h$. Computing it once per bucket and
applying a fast Fourier transform to the $b_i$ sums gives all $b_i$
scores in $O(|\mathcal A_i|+b_i\log b_i)$ arithmetic operations. Since
$\sum_i b_i\log b_i\le B\sum_i\log b_i=nB$, Step~4 uses
$O(|\mathcal A_J|+nB)$ operations.

\lead{Total time}
With random access to $\mathcal T$, a draw takes $\poly(n)$ time,
and the final check scans $\mathcal T$ once. Then
\begin{equation}\label{eq:onecost}
 T\le\poly(n)\bigl[m+(r+1)|\mathcal A_J|+nB\bigr]
             =2^{O(n/\log\ell)}.
\end{equation}
The three terms account for Step~1 and the final check, for Steps~2
to~4, and for the Fourier transforms.
For the last equality, the estimate after \eqref{eq:poolsize} and
$J\ge(\log\ell)/2-1$ give $\log|\mathcal A_J|=O(n/\log\ell)$ and
$\log B=\lceil n/J\rceil=O(n/\log\ell)$. By \eqref{eq:uniform},
$\log m=O(\ell+\log n)$, and $\ell\le\sqrt n=O(n/\log\ell)$. The factor
$r\le n$ adds only $\log n$ to the exponent.

\lead{The choice $\ell=\lfloor\sqrt n\rfloor$}
Here $r\le2\sqrt n$ and $2^J\le\sqrt\ell\le n^{1/4}$. Hence
$\log(1/\Delta)=2^{J-1}r\log(2/\alpha)=O_\alpha(n^{3/4})$ and
$|\mathcal A_J|=2^{J-1}P=O_c(n^{5/4}B/\Delta^2)$, which gives the counts
in \cref{tab:operations}. Since $\log\ell\ge(\log n)/2-1$, the total
time is $2^{O(n/\log n)}$.

\begin{proposition}[Recovery of an isolated peak]\label[proposition]{prop:isolated}
Fix $c>0$. Suppose the score in \eqref{eq:measurement} satisfies
\eqref{eq:isolation} with $\alpha$ and $\ell$ as in \cref{sec:sieve}. For sufficiently large $n$,
\cref{alg:sieve} returns $s$ with probability at least $1-2^{-cn}$
using $O_c(n2^{2\ell})$ measured samples and $2^{O(n/\log\ell)}$ total time.
\end{proposition}
\begin{proof}
Suppose the table satisfies \eqref{eq:uniform} and the lists satisfy
\eqref{eq:listacc}. Then \eqref{eq:gap}
holds, and at every level the list score of $s_i$ has magnitude at
least $7\Delta/8$ and all the others at most $3\Delta/8$, as in
\cref{sec:plan}.
The first comparison gives $t_1=s_1$. If $t_{i-1}=s_{i-1}$, the
candidates in \eqref{eq:children} include $s_i$, so $t_i=s_i$. Induction
gives $t_J=s$. Since
$|\gamma_{\mathcal T}(s)|\ge\alpha-2^{-\ell}/100\ge 3\alpha/4$ for large $n$,
the final check accepts $s$. Each of the assumptions fails with
probability at most $2^{-(c+2)n}$, by the choice of $m$, by
\eqref{eq:poolerror} with \eqref{eq:poolsize}, and by the bound on key
ties. This sums to at most $2^{-cn}$. The resource bounds follow from
\eqref{eq:uniform} and \eqref{eq:onecost}.
\end{proof}

\begin{table}[!htb]
\caption{Resources for one isolated peak with fixed $\alpha$.}
\label{tab:operations}
\centering\renewcommand{\arraystretch}{1.13}
\setlength{\tabcolsep}{3.4pt}
\begin{tabular*}{\linewidth}{@{\extracolsep{\fill}}llcc@{}}
 \toprule
 Operation & Resource & Count or bound & $\ell=\lfloor\sqrt n\rfloor$ \\
 \midrule
 Measurement & Measured samples & $m$ & $O_c(n2^{2\lfloor\sqrt n\rfloor})$\\
 Product & Products made & $|\mathcal A_J|=2^{J-1}P$ & $O_c(n^{5/4}B/\Delta^2)$\\
         & Draws from $\mathcal T$ & $r|\mathcal A_J|$ & $O_c(n^{7/4}B/\Delta^2)$\\
 Pairing & Input samples & $<2|\mathcal A_J|$ & $O_c(n^{5/4}B/\Delta^2)$\\
 Storage & Samples in all lists & $\sum_i|\mathcal A_i|<2|\mathcal A_J|$ & $O_c(n^{5/4}B/\Delta^2)$\\
 Recovery & Arithmetic operations & $O(|\mathcal A_J|+nB)$ & $O_c(n^{5/4}B/\Delta^2)$\\
 Verification & Table entries read & $m$ & $O_c(n2^{2\lfloor\sqrt n\rfloor})$\\
 \bottomrule
\end{tabular*}
\end{table}

\FloatBarrier
\section{Recovering the noisy hidden shift}\label{sec:pattern}

We now prove the quantum bounds of \cref{th:shift}. For $N=2^n$ write
the two strings in
\cref{prob:shift} as signs. The $f(y)$ are independent uniform signs (0 as +1 and 1 as -1) and
\begin{equation}\label{eq:model}
 g(y)=f(y+s)\xi_y,\qquad
 \Prb(\xi_y=-1)=p\le\theta<1/2 .
\end{equation}
The $\xi_y$ are independent of one another and of $f$. Both strings
stay fixed throughout the algorithm.

At the true shift $s$, the product $f(y+s)g(y)$ is exactly $\xi_y$.
At any other shift, the two source signs are independent. Hence
\begin{equation}\label{eq:curve}
 C_{fg}(t)=\frac1N\sum_{y\in\Z_N} f(y+t)g(y),
 \qquad \E C_{fg}(t)=(1-2p)\ind\{t=s\}.
\end{equation}
We need the separation to hold for the particular strings we measure.

\begin{lemma}[One peak in the observed strings]\label[lemma]{lem:peak}
Let $\beta_0=1-2\theta$. With probability $1-o(1)$ over $f$ and the
noise, we have
\begin{equation}\label{eq:promise}
 C_{fg}(s)\ge\beta_0/2,\qquad
 \max_{t\ne s}|C_{fg}(t)|\le 4\sqrt{n/N}.
\end{equation}
\end{lemma}
\begin{proof}
At the true shift, \eqref{eq:model} gives
$f(y+s)g(y)=f(y+s)^2\xi_y=\xi_y$, so $C_{fg}(s)=N^{-1}\sum_y\xi_y$. The
$\xi_y$ are independent, lie in $[-1,1]$ and have mean
$1-2p\ge\beta_0$. By Hoeffding's inequality,
\[
 \Prb\{C_{fg}(s)<\beta_0/2\}
 \le\Prb\Bigl\{\frac1N\sum_y\xi_y<(1-2p)-\frac{\beta_0}2\Bigr\}
 \le\exp(-N\beta_0^2/8).
\]

Now fix a wrong shift $t\ne s$ and the entire noise pattern
$(\xi_y)_y$. The noise is independent of $f$, so the $N$ signs $f(x)$
are still independent and uniform. By \eqref{eq:model},
\[
 C_{fg}(t)=\frac1N\sum_{y\in\Z_N}f(y+t)f(y+s)\,\xi_y .
\]
Since $t\ne s$, the positions $y+t$ and $y+s$ differ for every $y$. The
signs $f(y+t)$ and $f(y+s)$ are then independent, so their product is
$+1$ or $-1$ with probability $1/2$ each, and every summand has mean
zero. The conditional mean of $C_{fg}(t)$ is
therefore zero.

An average of $N$ independent uniform signs has standard deviation
$1/\sqrt N$, and we show that $C_{fg}(t)$ is not much larger. Its summands are not
independent, because each sign $f(x)$ enters two of them, those with
$y=x-t$ and $y=x-s$. Hoeffding's inequality therefore does not apply
directly, and we use the bounded differences
inequality~\cite{mcdiarmid}. Let $F$ be a function of independent random
variables that changes by at most $c_x$ when only the variable with
index $x$ changes. Then, for every $u>0$,
\[
 \Prb\{|F-\E F|>u\}\le2\exp\Bigl(-\frac{2u^2}{\sum_xc_x^2}\Bigr).
\]
We apply this to $F=C_{fg}(t)$ as a function of the signs $f(x)$.
Flipping $f(x)$ changes the sign of the two summands that contain it and
leaves the others unchanged. Each of the two changes by $2$, so
$C_{fg}(t)$ changes by at most $c_x=4/N$, and
$\sum_xc_x^2=N(4/N)^2=16/N$. Hence
\[
 \Prb\bigl\{|C_{fg}(t)|>u\mid (\xi_y)_y\bigr\}
 \le 2\exp\Bigl(-\frac{2u^2}{16/N}\Bigr)=2\exp(-Nu^2/8).
\]

There are $N-1$ wrong shifts, so the bound for a single shift has to be
much smaller than $1/N=2^{-n}$. Take $u=4\sqrt{n/N}$, so that
$Nu^2/8=2n$. Each wrong shift then has $|C_{fg}(t)|>u$ with probability
at most $2e^{-2n}$, and by a union bound this happens for some wrong
shift with probability at most $2Ne^{-2n}=2(2/e^2)^n=o(1)$. This bound
is the same for every noise pattern. The unconditional probability is
the average of the conditional one over the noise, so it obeys the same
bound. Together with the bound at $s$, this proves \eqref{eq:promise}
with probability $1-o(1)$.
\end{proof}

\begin{proof}[Proof of \cref{th:shift}]
Fix any pair of strings satisfying \eqref{eq:promise}. Put
$\alpha=\beta_0/8$, which the decoder knows because $\theta$ is known.
By \eqref{eq:measurement},
\[
 |\gamma(s)|\ge\alpha,\qquad
 \max_{t\ne s}|\gamma(t)|\le\sqrt{n/N}.
\]
The scan of \cref{sec:scan} thus recovers $s$ with $O(n)$ queries
and $\tO(2^n)$ time. Since $\sqrt{n/N}=o(2^{-\sqrt n})$,
\eqref{eq:isolation} holds for both choices of $\ell$ below.
By \cref{prop:isolated} and the constant query cost per measurement,
\[
 \begin{array}{c@{\qquad}c@{\qquad}c}
 \ell & \text{Quantum queries} & \text{Total time}\\[2pt]
 \lfloor\sqrt n\rfloor & 2^{O(\sqrt n)} & 2^{O(n/\log n)}\\
 \lfloor\sqrt{\log n}\rfloor & n^{1+o(1)} & 2^{O(n/\log\log n)} .
 \end{array}
\]
All queries precede classical decoding. The probability of failure
is at most the $o(1)$ probability that \eqref{eq:promise} fails plus
the conditional failure bound $2^{-cn}$ of the decoder.
\end{proof}

\section{Correlation search for two bounded functions}\label{sec:fgproof}

We now prove \cref{th:fg}. Three things change compared with
\cref{sec:tables,sec:decoder}: the functions take real values, there
may be several large correlations, and the threshold $a$ may decrease
with $n$.

\begin{proof}[Proof of \cref{th:fg}]
For $f$ and $g$ with values in $[-1,1]$, we obtain the score
\eqref{eq:measurement} by rounding to random signs. In each run, draw
two independent thresholds $u,v$ uniformly from $[0,1)$ and run the
measurement of \cref{sec:fourier} on the signs
\[
 F(x)=2\ind\{u<(1+f(x))/2\}-1,\qquad
 G(y)=2\ind\{v<(1+g(y))/2\}-1 .
\]
Each
run draws new thresholds.

Fix $x$ and $y$. Since $(1+f(x))/2$ lies in $[0,1]$, the event
$u<(1+f(x))/2$ has probability $(1+f(x))/2$. Thus $F(x)$ is $+1$ with
this probability and $-1$ otherwise, and
\[
 \E F(x)=\frac{1+f(x)}2-\frac{1-f(x)}2=f(x).
\]
In the same way $\E G(y)=g(y)$. The sign $F(x)$ depends only on $u$ and
$G(y)$ only on $v$, so the two signs are independent and
$\E[F(x)G(y)]=f(x)g(y)$. For fixed thresholds, a run is the measurement
of \cref{sec:fourier} on the strings of signs $F$ and $G$, and
\eqref{eq:measurement} gives the mean $\frac1{4N}\sum_yF(y+t)G(y)$.
Averaging over the thresholds therefore gives
\[
 \gamma(t)=\E[\Lambda\omega_N^{-Kt}]
   =\frac{1}{4N}\sum_y \E[F(y+t)G(y)]
   =\frac{1}{4N}\sum_y f(y+t)g(y)
   =\frac14 C_{fg}(t).
\]

Put $\alpha=a/4$. It remains to identify all shifts with
$|\gamma(t)|\ge\alpha$ while excluding those with $|\gamma(t)|<\alpha/2$.

\lead{Scanning all shifts}
Use \eqref{eq:concentration} with $\varepsilon=\alpha/8$.
With $m=\lceil C n/a^2\rceil$ for $C$ sufficiently large depending on
$c$, all estimates meet this accuracy with probability at least $1-2^{-cn}$.
Keep every $t$ with $|\gamma_{\mathcal T}(t)|\ge3\alpha/4$.
A magnitude at least $\alpha$ gives an estimate of magnitude at least
$7\alpha/8$, and one below $\alpha/2$ gives less than $5\alpha/8$.
This proves \eqref{eq:fglist} in $\tO(2^n/a^2)$ time.

\lead{Generating the samples}
Use the same table $\mathcal T$ and the same chain of lists
$\mathcal A_i$ as in \cref{alg:sieve}, with $\ell=\lfloor\sqrt n\rfloor$.
The threshold may now decrease with $n$. Since
$\alpha\ge n^{-d}/4$, we have $2^{-\ell}=o(\alpha)$ and
\[
 \log(1/\Delta)=r2^{J-1}\log(2/\alpha)
       =O_d(n^{3/4}\log n)=o(n/J).
\]
Thus \eqref{eq:separation} still follows from \eqref{eq:smalltail}. The table estimate
\eqref{eq:uniform} uses only independence of the measurements and
boundedness of the phases. Given the table, \eqref{eq:poolerror}
holds for any number of peaks. The bound above on $\log(1/\Delta)$
ensures that \eqref{eq:poolsize} still gives accuracy $\Delta/8$
with conditional failure probability at most $2^{-(c+2)n}$.

\lead{Recovering the list}
Start with $\laglist_0=\{0\}$. At $M_i$ test the extensions of
every retained residue on the same $\mathcal A_i$ and keep
\[
 \laglist_i=\bigl\{t\in\Z_{M_i}:t\bmod M_{i-1}\in\laglist_{i-1},\
                        |\gamma_{\mathcal A_i}(t)|\ge\Delta/2\bigr\}.
\]
Assume the table error is at most $2^{-\ell}/100$ and all the errors in
\eqref{eq:poolerror} are at most $\Delta/8$. Each shift $t$ with
$|\gamma(t)|\ge\alpha$ then has $|\gamma_{\mathcal T}(t)|\ge\alpha/2$.
By \eqref{eq:power} and the lower bound in \eqref{eq:bounds}, the
reference score of $t\bmod M_i$
has magnitude at least $\Delta$. Its estimate has magnitude at least
$7\Delta/8$, so the residue survives at every level, even when it
represents several peaks. Thus $t\in\laglist_J$. Apply the scan
cutoff $|\gamma_{\mathcal T}(t)|\ge3\alpha/4$ to $\laglist_J$ to obtain
\eqref{eq:fglist}, since $2^{-\ell}/100\le\alpha/8$ for large $n$.

\lead{Bounding the number of tests}
By \eqref{eq:uniform}, \eqref{eq:power} and \eqref{eq:separation},
\begin{equation}\label{eq:energy}
 \sum_{t:\,|\gamma(t)|\le 2^{-\ell}}|\gamma_J(t)|^2
 \le N(2^{1-\ell})^{2r}\le\Delta^2/16 .
\end{equation}
For a class containing only such shifts, iterating \eqref{eq:contract}
bounds its reference score by $\Delta/4$ in magnitude. Its estimated
magnitude is at most $\Delta/4+\Delta/8=3\Delta/8$. Thus every retained
class contains a shift with $|\gamma(t)|>2^{-\ell}$. The classes at each
level are disjoint and $\sum_t|\gamma(t)|^4\le n^A$ by
\eqref{eq:fgmoment}, since $|\gamma(t)|\le|C_{fg}(t)|$.
At most $H=\lceil n^A2^{4\ell}\rceil$ shifts satisfy
$|\gamma(t)|>2^{-\ell}$, so $|\laglist_i|\le H$. Report failure if a list
exceeds this cap. This cannot happen on the two accuracy events.

\lead{Query and time bounds}
With $|\mathcal A_J|=2^{J-1}P$ as in \eqref{eq:poolsize}, we apply
\eqref{eq:blockfft} at $M_i$ for each of at most $H$ retained
residues from $M_{i-1}$. Each uses the same $\mathcal A_i$. At most
$H$ final checks read $\mathcal T$. Hence
\begin{equation}\label{eq:cost}
 T\le\poly(n)\bigl[m+r|\mathcal A_J|+H(|\mathcal A_J|+nB+m)\bigr]=2^{O(n/\log n)}.
\end{equation}
Indeed, $\log H,\log m=O(\sqrt n)$ and \eqref{eq:poolsize} gives
$\log|\mathcal A_J|=\log B+O_d(n^{3/4}\log n)=O(n/\log n)$.
The $m=O_c(n2^{2\ell})$ measurements require $2^{O(\sqrt n)}$ queries.
As in \cref{prop:isolated}, the two error probabilities sum to at most $2^{-cn}$.
\end{proof}

\section{Discussion}\label{sec:end}

\lead{More shift problems}
Noisy hidden shift is a simple model of tasks that ask for the shift
at which two signals correlate. \Cref{th:fg} already allows fixed
real-valued functions with several peaks. We expect the algorithm to speed up
other problems of this kind, such as the synchronization and matching
tasks of \cref{sec:intro-context}. Open cases include patterns much shorter than
the text, noise that is not independent, and shifts in two or more
dimensions, as in images.

\lead{PTPF for other problems}
The filter of \cref{sec:encoding} is not specific to shifts. For
arbitrary matrices and labels, it keeps the terms with label zero in an
\mbox{off-diagonal} block, without postselection. Here the labels compare two
function values and a Fourier measurement reads the block. Different
labels keep different terms, and the block can be measured in other
ways. We do not know which other problems this solves. The signal
is the surviving sum, so the filter helps most when this sum is not too
small.

\lead{Weak superpolynomial speedups}
In total time, our speedup is far from exponential. The time $2^{O(n/\log n)}$ lowers
the exponent of the classical bound $2^{n/2}$ only by a factor of order
$\log n$. The speedup still exceeds every polynomial one.
Error-corrected quantum computers have much lower clock rates than
classical ones, and Babbush et~al.~\cite{babbush} argue that this
slowdown leaves no advantage for quadratic speedups on early
fault-tolerant devices. Their argument does not apply asymptotically
to this weak superpolynomial speedup. We ask whether quantum
algorithms can reduce other classical costs of $2^{\Omega(n)}$ to
$2^{O(n/\log n)}$.

\section*{Acknowledgments}

Z.S. would like to thank Daniel Stilck França for insightful discussions and comments. Z.S. would also like to thank Aram Harrow and Yihui Quek for discussions during the early stage of the idea of PTPF. Z.S. acknowledges support by the ERC grant GIFNEQ 101163938.

\section*{Use of AI tools}

The starting ideas of this work, the Pauli encoding and the
non-diagonal density matrix encoding, come from the author's earlier
papers~\cite{shang,sgaz} before the AI era. GPT-6.3 Astra (OpenAI) helped to discover that
they can be used to obtain a quantum speedup for noisy hidden shift.
GPT-6.3 Astra and Claude Fable~5.2 (Anthropic) assisted with the
writing. The author checked the results, simplified the proofs and
revised the writing, and takes full responsibility for the content of
this paper.

\Needspace{6\baselineskip}
\phantomsection
\addcontentsline{toc}{section}{References}
\nocite{bera,castelazo,eh}
\bibliographystyle{alpha}
\bibliography{references}

@inproceedings{andoni,
  author = {A. Andoni and H. Hassanieh and P. Indyk and D. Katabi},
  title = {{Shift finding in sub-linear time}},
  booktitle = {Proceedings of the 24th Annual ACM--SIAM Symposium on Discrete Algorithms (SODA)},
  pages = {457--465},
  publisher = {SIAM},
  year = {2013},
  doi = {10.1137/1.9781611973105.33},
  note = {\href{https://doi.org/10.1137/1.9781611973105.33}{\path{doi:10.1137/1.9781611973105.33}}}
}

@inproceedings{andoninguyen,
  author = {A. Andoni and H. L. Nguyen},
  title = {{Near-optimal sublinear time algorithms for Ulam distance}},
  booktitle = {Proceedings of the 21st Annual ACM--SIAM Symposium on Discrete Algorithms (SODA)},
  pages = {76--86},
  publisher = {SIAM},
  year = {2010},
  doi = {10.1137/1.9781611973075.8},
  note = {\href{https://doi.org/10.1137/1.9781611973075.8}{\path{doi:10.1137/1.9781611973075.8}}}
}

@inproceedings{batu,
  author = {T. Batu and F. Erg{\"u}n and J. Kilian and A. Magen and S. Raskhodnikova and R. Rubinfeld and R. Sami},
  title = {{A sublinear algorithm for weakly approximating edit distance}},
  booktitle = {Proceedings of the 35th Annual ACM Symposium on Theory of Computing (STOC)},
  pages = {316--324},
  publisher = {ACM},
  year = {2003},
  doi = {10.1145/780542.780590},
  note = {\href{https://doi.org/10.1145/780542.780590}{\path{doi:10.1145/780542.780590}}}
}

@article{bennett,
  author = {C. H. Bennett},
  title = {{Logical reversibility of computation}},
  journal = {IBM Journal of Research and Development},
  volume = {17},
  number = {6},
  pages = {525--532},
  year = {1973},
  doi = {10.1147/rd.176.0525},
  note = {\href{https://doi.org/10.1147/rd.176.0525}{\path{doi:10.1147/rd.176.0525}}}
}

@incollection{bhmt,
  author = {G. Brassard and P. H{\o}yer and M. Mosca and A. Tapp},
  title = {{Quantum amplitude amplification and estimation}},
  booktitle = {Quantum Computation and Information},
  series = {Contemporary Mathematics},
  volume = {305},
  pages = {53--74},
  publisher = {American Mathematical Society},
  year = {2002},
  doi = {10.1090/conm/305/05215},
  note = {\href{https://doi.org/10.1090/conm/305/05215}{\path{doi:10.1090/conm/305/05215}}}
}

@article{bkw,
  author = {A. Blum and A. Kalai and H. Wasserman},
  title = {{Noise-tolerant learning, the parity problem, and the statistical query model}},
  journal = {Journal of the ACM},
  volume = {50},
  number = {4},
  pages = {506--519},
  year = {2003},
  doi = {10.1145/792538.792543},
  note = {\href{https://doi.org/10.1145/792538.792543}{\path{doi:10.1145/792538.792543}}}
}

@article{babbush,
  author = {R. Babbush and J. R. McClean and M. Newman and C. Gidney and S. Boixo and H. Neven},
  title = {{Focus beyond quadratic speedups for error-corrected quantum advantage}},
  journal = {PRX Quantum},
  volume = {2},
  number = {1},
  pages = {010103},
  year = {2021},
  doi = {10.1103/PRXQuantum.2.010103},
  note = {\href{https://doi.org/10.1103/PRXQuantum.2.010103}{\path{doi:10.1103/PRXQuantum.2.010103}}}
}

@inproceedings{bera,
  author = {D. Bera and S. Maitra and S. A. P. V. Tharrmashastha},
  title = {{Efficient quantum algorithms related to autocorrelation spectrum}},
  booktitle = {Progress in Cryptology -- INDOCRYPT 2019},
  series = {Lecture Notes in Computer Science},
  volume = {11898},
  pages = {415--432},
  publisher = {Springer},
  year = {2019},
  doi = {10.1007/978-3-030-35423-7_21},
  note = {\href{https://doi.org/10.1007/978-3-030-35423-7_21}{\path{doi:10.1007/978-3-030-35423-7_21}}}
}

@misc{cam,
  author = {C. Cros and P.-O. Amblard and J. H. Manton},
  title = {{VAR estimators using binary measurements}},
  howpublished = {\href{https://arxiv.org/abs/2008.09882}{arXiv:2008.09882}},
  year = {2020},
  archivePrefix = {arXiv},
  eprint = {2008.09882},
  url = {https://arxiv.org/abs/2008.09882}
}

@inproceedings{ckor,
  author = {A. M. Childs and R. Kothari and M. Ozols and M. Roetteler},
  title = {{Easy and hard functions for the Boolean hidden shift problem}},
  booktitle = {8th Conference on the Theory of Quantum Computation, Communication and Cryptography (TQC)},
  series = {Leibniz International Proceedings in Informatics},
  volume = {22},
  pages = {\mbox{50--79}},
  publisher = {Schloss Dagstuhl},
  year = {2013},
  doi = {10.4230/LIPIcs.TQC.2013.50},
  note = {\href{https://doi.org/10.4230/LIPIcs.TQC.2013.50}{\path{doi:10.4230/LIPIcs.TQC.2013.50}}}
}

@article{castelazo,
  author = {G. Castelazo and Q. T. Nguyen and G. {De Palma} and D. Englund and S. Lloyd and B. T. Kiani},
  title = {{Quantum algorithms for group convolution, cross-correlation, and equivariant transformations}},
  journal = {Physical Review A},
  volume = {106},
  number = {3},
  pages = {032402},
  year = {2022},
  doi = {10.1103/PhysRevA.106.032402},
  note = {\href{https://doi.org/10.1103/PhysRevA.106.032402}{\path{doi:10.1103/PhysRevA.106.032402}}}
}

@inproceedings{cvd,
  author = {A. M. Childs and W. van Dam},
  title = {{Quantum algorithm for a generalized hidden shift problem}},
  booktitle = {Proceedings of the 18th Annual ACM--SIAM Symposium on Discrete Algorithms (SODA)},
  pages = {1225--1234},
  publisher = {SIAM},
  year = {2007},
  archivePrefix = {arXiv},
  eprint = {quant-ph/0507190},
  url = {https://arxiv.org/abs/quant-ph/0507190},
  note = {\href{https://arxiv.org/abs/quant-ph/0507190}{arXiv:quant-ph/0507190}}
}

@inproceedings{eh,
  author = {M. Ettinger and P. H{\o}yer},
  title = {{On quantum algorithms for noncommutative hidden subgroups}},
  booktitle = {Proceedings of the 16th Annual Symposium on Theoretical Aspects of Computer Science (STACS)},
  series = {Lecture Notes in Computer Science},
  volume = {1563},
  pages = {478--487},
  publisher = {Springer},
  year = {1999},
  doi = {10.1007/3-540-49116-3_45},
  note = {\href{https://doi.org/10.1007/3-540-49116-3_45}{\path{doi:10.1007/3-540-49116-3_45}}}
}

@inproceedings{grr,
  author = {D. Gavinsky and M. Roetteler and J. Roland},
  title = {{Quantum algorithm for the Boolean hidden shift problem}},
  booktitle = {Computing and Combinatorics (COCOON)},
  series = {Lecture Notes in Computer Science},
  volume = {6842},
  pages = {158--167},
  publisher = {Springer},
  year = {2011},
  doi = {10.1007/978-3-642-22685-4_14},
  note = {\href{https://doi.org/10.1007/978-3-642-22685-4_14}{\path{doi:10.1007/978-3-642-22685-4_14}}}
}

@misc{habib,
  author = {R. Habib and S. Shahriar},
  title = {{Simple quantum algorithm for approximate $k$-mismatch problem}},
  howpublished = {\href{https://arxiv.org/abs/2510.02399}{arXiv:2510.02399}},
  year = {2025},
  archivePrefix = {arXiv},
  eprint = {2510.02399},
  url = {https://arxiv.org/abs/2510.02399}
}

@inproceedings{knw,
  author = {T. Kociumaka and J. Nogler and P. Wellnitz},
  title = {{Near-optimal-time quantum algorithms for \mbox{approximate} pattern matching}},
  booktitle = {Proceedings of the 36th Annual ACM--SIAM Symposium on Discrete \mbox{Algorithms} (SODA)},
  pages = {517--534},
  publisher = {SIAM},
  year = {2025},
  doi = {10.1137/1.9781611978322.15},
  note = {\href{https://doi.org/10.1137/1.9781611978322.15}{\path{doi:10.1137/1.9781611978322.15}}}
}

@article{kuperberg,
  author = {G. Kuperberg},
  title = {{A subexponential-time quantum algorithm for the dihedral hidden subgroup problem}},
  journal = {SIAM Journal on Computing},
  volume = {35},
  number = {1},
  pages = {170--188},
  year = {2005},
  doi = {10.1137/S0097539703436345},
  note = {\href{https://doi.org/10.1137/S0097539703436345}{\path{doi:10.1137/S0097539703436345}}}
}

@book{lastpenrose,
  author = {G. Last and M. Penrose},
  title = {Lectures on the Poisson Process},
  series = {Institute of Mathematical Statistics Textbooks},
  publisher = {Cambridge University Press},
  year = {2017},
  doi = {10.1017/9781316104477},
  note = {\href{https://doi.org/10.1017/9781316104477}{\path{doi:10.1017/9781316104477}}}
}

@inproceedings{lyubashevsky,
  author = {V. Lyubashevsky},
  title = {{The parity problem in the presence of noise, decoding random linear codes, and the subset sum problem}},
  booktitle = {Approximation, Randomization and Combinatorial Optimization (APPROX-RANDOM)},
  series = {Lecture Notes in Computer Science},
  volume = {3624},
  pages = {378--389},
  publisher = {Springer},
  year = {2005},
  doi = {10.1007/11538462_32},
  note = {\href{https://doi.org/10.1007/11538462_32}{\path{doi:10.1007/11538462_32}}}
}

@incollection{mcdiarmid,
  author = {C. McDiarmid},
  title = {{On the method of bounded differences}},
  booktitle = {Surveys in Combinatorics, 1989},
  series = {London Mathematical Society Lecture Note Series},
  volume = {141},
  pages = {148--188},
  publisher = {Cambridge University Press},
  year = {1989},
  doi = {10.1017/CBO9781107359949.008},
  note = {\href{https://doi.org/10.1017/CBO9781107359949.008}{\path{doi:10.1017/CBO9781107359949.008}}}
}

@article{montanaro,
  author = {A. Montanaro},
  title = {{Quantum pattern matching fast on average}},
  journal = {Algorithmica},
  volume = {77},
  number = {1},
  pages = {16--39},
  year = {2017},
  doi = {10.1007/s00453-015-0060-4},
  note = {\href{https://doi.org/10.1007/s00453-015-0060-4}{\path{doi:10.1007/s00453-015-0060-4}}}
}

@inproceedings{roetteler,
  author = {M. R{\"o}tteler},
  title = {{Quantum algorithms for highly non-linear Boolean functions}},
  booktitle = {Proceedings of the 21st Annual ACM--SIAM Symposium on Discrete Algorithms (SODA)},
  pages = {448--457},
  publisher = {SIAM},
  year = {2010},
  doi = {10.1137/1.9781611973075.37},
  note = {\href{https://doi.org/10.1137/1.9781611973075.37}{\path{doi:10.1137/1.9781611973075.37}}}
}

@article{sgaz,
  author = {Z.-X. Shang and N. Guo and D. An and Q. Zhao},
  title = {{Designing a nearly optimal quantum algorithm for linear differential equations via Lindbladians}},
  journal = {Physical Review Letters},
  volume = {135},
  number = {12},
  pages = {120604},
  year = {2025},
  doi = {10.1103/cvl9-97qg},
  note = {\href{https://doi.org/10.1103/cvl9-97qg}{\path{doi:10.1103/cvl9-97qg}}}
}

@misc{shang,
  author = {Z.-X. Shang},
  title = {{Pauli quantum computing: $I$ as $\lvert 0\rangle$ and $X$ as $\lvert 1\rangle$}},
  howpublished = {\href{https://arxiv.org/abs/2412.03109}{arXiv:2412.03109}},
  year = {2024},
  archivePrefix = {arXiv},
  eprint = {2412.03109},
  url = {https://arxiv.org/abs/2412.03109}
}

@article{vdhi,
  author = {W. van Dam and S. Hallgren and L. Ip},
  title = {{Quantum algorithms for some hidden shift problems}},
  journal = {SIAM Journal on Computing},
  volume = {36},
  number = {3},
  pages = {763--778},
  year = {2006},
  doi = {10.1137/S009753970343141X},
  note = {\href{https://doi.org/10.1137/S009753970343141X}{\path{doi:10.1137/S009753970343141X}}}
}

@article{bbbv,
  author = {C. H. Bennett and E. Bernstein and G. Brassard and U. Vazirani},
  title = {{Strengths and weaknesses of quantum computing}},
  journal = {SIAM Journal on Computing},
  volume = {26},
  number = {5},
  pages = {1510--1523},
  year = {1997},
  doi = {10.1137/S0097539796300933},
  note = {\href{https://doi.org/10.1137/S0097539796300933}{\path{doi:10.1137/S0097539796300933}}}
}

@article{shor,
  author = {P. W. Shor},
  title = {{Polynomial-time algorithms for prime factorization and discrete logarithms on a quantum computer}},
  journal = {SIAM Journal on Computing},
  volume = {26},
  number = {5},
  pages = {1484--1509},
  year = {1997},
  doi = {10.1137/S0097539795293172},
  note = {\href{https://doi.org/10.1137/S0097539795293172}{\path{doi:10.1137/S0097539795293172}}}
}

@inproceedings{grover,
  author = {L. K. Grover},
  title = {{A fast quantum mechanical algorithm for database search}},
  booktitle = {Proceedings of the 28th Annual ACM Symposium on Theory of Computing (STOC)},
  pages = {212--219},
  publisher = {ACM},
  year = {1996},
  doi = {10.1145/237814.237866},
  note = {\href{https://doi.org/10.1145/237814.237866}{\path{doi:10.1145/237814.237866}}}
}

@article{wso,
  author = {D. Wei and C. K. Sestok and A. V. Oppenheim},
  title = {{Sparse filter design under a quadratic constraint: Low-complexity algorithms}},
  journal = {IEEE Transactions on Signal Processing},
  volume = {61},
  number = {4},
  pages = {857--870},
  year = {2013},
  doi = {10.1109/TSP.2012.2229996},
  note = {\href{https://doi.org/10.1109/TSP.2012.2229996}{\path{doi:10.1109/TSP.2012.2229996}}}
}
\end{document}